\documentclass[11pt,a4paper]{article}
\usepackage{geometry}
\usepackage{graphicx}%
\usepackage{multirow}%
\usepackage{amsmath,amssymb,amsfonts}%
\usepackage{amsthm}%
\usepackage{mathrsfs}%
\usepackage[title]{appendix}%
\usepackage{xcolor}%
\usepackage{textcomp}%
\usepackage{manyfoot}%
\usepackage{booktabs}%
\usepackage{algorithm}%
\usepackage{algorithmicx}%
\usepackage{algpseudocode}%
\usepackage{listings}%
\usepackage{upgreek}

\usepackage[utf8]{inputenc}
\usepackage[british]{babel}
\usepackage{times}
\usepackage{tabularx}
\usepackage{enumitem}
\usepackage{upgreek}
\usepackage{dsfont}
\usepackage{pdflscape}
\usepackage{float}
\usepackage{multirow}
\usepackage{epstopdf}
\usepackage{booktabs}
\usepackage{makecell}
\usepackage{marvosym}
\usepackage{subcaption}
\usepackage{changes}
\usepackage{verbatim}
\usepackage{array}
\usepackage{siunitx}
\usepackage[left]{lineno}
\usepackage{tikz}
\usetikzlibrary{decorations.markings, arrows.meta}
\usepackage{hyperref}
\hypersetup{colorlinks=true, linkcolor=blue, citecolor=blue, urlcolor=blue}
\usepackage{bookmark}

\usepackage[normalem]{ulem}

\usepackage[round,authoryear]{natbib}  
\usepackage{authblk}

\newtheorem{theorem}{Theorem}
\newtheorem{theoremx}{Theorem}

\newtheorem{proposition}[theorem]{Proposition}%
\newtheorem{remark}{Remark}%

\newtheorem{definition}{Definition}%

\newtheorem*{mypropJC}{Proposition [Jury Condition]}
\newtheorem{lemma}{Lemma}

\newtheorem{notation}{Notation}

\title{Spreading speed of an impulsive reaction--diffusion system modelling vector-borne epidemics in a seasonal environment}

\author[1]{Michela Sabbatino\thanks{Corresponding author: \href{mailto:michela.sabbatino@unitn.it}{michela.sabbatino@unitn.it}}}
\author[1]{Andrea Pugliese\thanks{\href{mailto:andrea.pugliese@unitn.it}{andrea.pugliese@unitn.it}}}
\author[1]{Cinzia Soresina\thanks{\href{mailto:cinzia.soresina@unitn.it}{cinzia.soresina@unitn.it}}}
\affil[1]{Department of Mathematics, University of Trento, Via Sommarive 14, 38123 Povo (Trento), Italy}
\date{}

\begin{document}

\maketitle


\abstract{ 
    We study the spatial spread of a vector-borne disease in a seasonal environment, motivated by the epidemiology of the West Nile virus in temperate climates.
    The model is based on a reaction--diffusion SIS--SI system for host and vector populations, active during a transmission season, coupled with impulsive survival conditions at the start of each new season.
    This structure leads to a discrete-time recursion combining the reaction--diffusion dynamics over one active season with the inter-seasonal survival pulse.
    For initial conditions with compact support, we prove the existence of an asymptotic propagation speed and provide an explicit formula for it.
    Numerical simulations validate the theoretical speed for two classes of initial conditions.
    Finally, we present simulations of an SIR--SI model, which displays qualitatively similar behaviour but a lower endemic level behind the front, consistent with the presence of a recovered and immune host class.
}


\maketitle

\section{Introduction}\label{Introduction}

Vector-borne diseases~\citep{martcheva_introduction_2015}, caused by the transmission of pathogens between a vector population and a host population through the bite of infected insects, represent a major public health concern worldwide.
West Nile virus (WNV) is an example: a flavivirus maintained in a transmission cycle between \textit{Culex} mosquitoes and avian hosts, with humans and horses as incidental hosts~\citep{campbell_west_2002}. It was first detected in New York in 1999~\citep{kilpatrick_west_2006} and has spread rapidly across North America.
Since then, it has persisted in Europe, including northern Italy, where it has caused epidemics each summer since 2008~\citep{barzon_large_2013, rizzo_west_2016}.

Understanding the mechanism that governs the spatial spread of these diseases is crucial from both a theoretical and practical perspective.
Indeed, it is essential for designing effective control strategies in endemic areas and for predicting how and when outbreaks will occur in previously uninfected regions.
From this predictive perspective, an important topic in mathematical epidemiology is finding the speed at which an epidemic front advances into a susceptible region~\citep{shigesada_biological_1997}.

In 1937, \citet{fisher_wave_1937} and~\citet{kolmogorov_etude_1937} studied spatial spread in population biology.
These articles analysed a scalar reaction--diffusion equation of the form $u_t = D u_{xx} + f(u)$ in the unbounded domain $x \in \mathbb{R}$, where $u(t,x)$ is the population density, $D>0$ is the diffusion coefficient, and $f(u)$ is a reaction term, the prototypical example being the logistic growth $f(u) = r u(1-u)$.
In the following decades the problem has been extensively studied, proving~\cite{britton_reaction_1986} the existence of travelling wave solutions $u(t,x) = w(x-ct)$ for every speed $c \geq c^* = 2\sqrt{D f'(0)}$, that is, $c^* = 2\sqrt{Dr}$ in the logistic case: stationary profiles that rigidly shift in space, connecting the equilibrium at carrying capacity to the extinction equilibrium.
The minimum wave speed $c^*$ was later shown to be the asymptotic propagation speed for initial conditions with compact support (see~\citet[Chapter~13]{murray_mathematical_2002}; \citet{aronson_multidimensional_1978}).
In other words, a population introduced in a bounded region of space eventually invades the whole domain with asymptotic speed $c^*$.

These ideas were subsequently extended to epidemic models.
For classical autonomous SIR and SIS models with spatial diffusion, the existence of travelling wave solutions connecting the disease-free equilibrium to the endemic equilibrium has been widely studied~\citep{volpert_traveling_1994}. 
Concerning vector-borne diseases, \citet{lewis_traveling_2006} established the existence of travelling waves for a basic SIS--SI model.
The authors derived a condition on the basic reproductive number $\mathcal{R}_0$ required for the existence of these waves and computed the minimum wave speed. 
However, autonomous systems cannot capture a fundamental characteristic of vector-borne diseases in temperate climates, namely the strong seasonal dependence of vector activity.
Indeed, in temperate climates mosquito activity becomes negligible during winter, so that transmission occurs only during the warm season, approximately from May to August~\citep{altizer_seasonality_2006}.

Seasonality introduces a very different mathematical structure: the dynamics are not governed by an autonomous system but by a time-periodic system in which active transmission alternates with a silent phase.
Several results are available on travelling waves in time-periodic reaction--diffusion systems modelling ecological or epidemiological processes (see, e.g.~\citet{zhao_existence_2011} or~\citet{bo_traveling_2018}). 
However, these models describe seasonality through continuously varying coefficients and do not account for a silent winter phase, which, as discussed below, is better represented by an impulsive formulation.

To reflect the seasonal epidemiology of WNV, we divide the year into two distinct phases: an active season of duration $T$, during which the infection spreads according to a reaction--diffusion system with constant parameters, followed by a winter period during which vector activity goes to zero.
Since vector activity and transmission are negligible during the winter season, we neglect its duration and let the dynamics evolve only during the active season.
The winter is thus reduced to an instantaneous impulse, at which only a fraction of the infected vectors and hosts survives and remains infected until the next year.
This impulsive structure naturally leads to a discrete-time recursion of the form $u_{n+1}(0, \cdot) = Q[u_n(0, \cdot)]$, where $u_n$ denotes the state of the system at the beginning of the season $n$, while the operator $Q$ accounts for the reaction--diffusion dynamics during the active season and the survival impulse between years. 
The mathematical structure of our problem therefore belongs to the general class of monotone discrete-time recursions, for which a well-established theory of spreading speeds is available.
In particular, the existence of an asymptotic speed of propagation for compactly supported initial data was established by~\citet{weinberger_long_1982} for scalar recursions and later extended to systems by~\citet{lui_biological_1989} and~\citet{li_spreading_2005}. 
These results generalise the classical theory of travelling waves to the discrete-time setting, where the relevant object is not a stationary wave but a periodically propagating front.
However, these papers deal with general biological models and, to our knowledge, they have not yet been applied to vector-borne diseases with winter survival.

In this work, we apply the theoretical framework developed by~\citet{lui_biological_1989} and~\citet{li_spreading_2005} to a seasonal reaction--diffusion SIS--SI model for vector-borne disease transmission, motivated by the epidemiology of West Nile virus. A similar approach was adopted by \citet{lewis_spreading_2012} to study the spreading speed of a single population in a seasonal environment. In a related ecological setting, \cite{banasiak2023spreading} used the theory of monotone recursion operators to establish the existence of travelling waves and characterise spreading speeds for impulsive reaction–diffusion systems, with an application to tree--grass interactions in fire-prone savannas.
Combining analytical results and numerical simulations, we establish the existence of an asymptotic spreading speed $c^*$ for the infection, show that behind the invasion front the solution converges to a seasonal periodic regime rather than to an endemic equilibrium, and numerically confirm that the observed propagation speed agrees with $c^*$.
These results can be used to predict how fast WNV spreads and how this depends on the length of the active season.

\medskip

The paper is organised as follows.
In Section~\ref{section: Mathematical Model of Spatial Transmission Dynamics} we introduce the theoretical framework of the spatial model with impulsive seasonality and set up the general notation. 
In particular, in Section~\ref{section: Non-Spatial Model}, we study the seasonal non-spatial model, and we establish the existence and uniqueness of a periodic steady state.
Section~\ref{section: Spatial Model} is devoted to the spatial dynamics: we verify the hypotheses of Lui's theory, which guarantees the existence of the asymptotic spreading speed $c^*$.
In Section~\ref{section: Numerical Simulation}, we present numerical simulations to compare the numerically computed propagation speed with the theoretical value $c^*$. Further numerical tests with diverse initial conditions are provided in the Supplementary Material, verifying that the asymptotic speed $c^*$ does not depend on the choice of initial data.
Furthermore, we extend the simulations to an SIR--SI model to illustrate the impact of host recovery and immunity. 
Since the monotonicity assumptions required by Lui's theory are not guaranteed for this system, the existence of a spreading speed cannot be established within this framework; nevertheless, the simulations show dynamics qualitatively similar to those of the SIS--SI system.
Finally, the Appendix contains the proofs of the theorems stated in the main paper.
The source code reproducing all numerical simulations is made available on GitHub~\citep{sabbatino_code_2026}.

\section{Mathematical model of spatial transmission dynamics} \label{section: Mathematical Model of Spatial Transmission Dynamics}

As discussed in the Introduction, we consider a spatial model for a vector-borne infection, where transmission occurs only during the "summer" (or active) season, while no transmission or diffusion occurs in the "winter" (or inactive) season.

To keep the epidemic model as simple as possible, we couple an SIS dynamics for the host population with an SI dynamics for the vector population.
Let $n$ denote the year of the epidemic cycle, $t\in [0, T]$ the time within the active season (where $T$ is the duration of the transmission period) and $x \in \mathbb{R}$ the spatial coordinate. The variables of the model are the following:
\begin{itemize}
    \item $S_n(t, x)$ denotes the fraction of susceptible hosts in year $n$ at time $t$ and location $x$;
    \item $I_n(t, x)$ denotes the fraction of infected hosts in year $n$ at time $t$ and location $x$;
    \item $X_n(t, x)$ denotes the fraction of susceptible vectors in year $n$ at time $t$ and location $x$;
    \item $Y_n(t, x)$ denotes the fraction of infected vectors in year $n$ at time $t$ and location $x$.
\end{itemize}

Again, for the sake of simplicity, we assume that total populations of both hosts and vectors remain constant and uniformly distributed in space during each active season.
Without loss of generality, we can scale the densities so that they are equal to 1.
Namely, we set
\begin{equation} \label{eq:normalised_variables} 
    \begin{cases}
        \begin{aligned}
            S_n(t,x) + I_n(t,x) &= 1, \\[1mm]
            X_n(t,x) + Y_n(t,x) &= 1,
        \end{aligned}
    \end{cases}
    \quad t\in [0, T], \, x \in \mathbb{R}.
\end{equation}

Hosts may recover at a rate $\gamma_1$ and immediately become susceptible again.
Vectors, once infected, do not recover: they remain infectious until they die at a rate $\gamma_2$. Since the vector population density is normalised to 1 (see~\eqref{eq:normalised_variables}), $\gamma_2$ simultaneously represents the mortality rate of infected vectors and the recruitment of new susceptible vectors, ensuring that the total vector population remains constant.
Combining the vector biting rate and the probability of transmission per bite, we assume that transmission occurs at rate $\beta_1$ when susceptible hosts encounter infectious vectors and, symmetrically, at rate $\beta_2$ when susceptible vectors bite infected hosts.
Since the population density has been scaled to 1 (see~\eqref{eq:normalised_variables}), the force of infection terms $\beta_1 S_n Y_n$ and $\beta_2 X_n I_n$ already incorporate the normalisation that in Ross--Macdonald-type models for vector-transmitted infections~\citep{smith_ross_2012} is achieved by dividing by host population density.
Hence, the intra-annual dynamics for the $n$-th year ($n \geq 1$) is described by the following system 
\begin{equation}\label{eq:Spatial_n_Full}
    \begin{cases}
        \begin{aligned}
            \frac{\partial S_n}{\partial t}&= D_{1} \frac{\partial^2 S_n}{\partial x^2} - \beta_1 S_n Y_n + \gamma_1 I_n,\\[1.5mm]
            \frac{\partial I_n}{\partial t} &= D_{1} \frac{\partial^2 I_n}{\partial x^2} + \beta_1 S_n Y_n - \gamma_1 I_n,\\[2mm]
            \frac{\partial X_n}{\partial t} &= D_{2} \frac{\partial^2 X_n}{\partial x^2} - \beta_2 X_n I_n+ \gamma_2 Y_n,\\[2mm]
            \frac{\partial Y_n}{\partial t} &= D_{2}\frac{\partial^2 Y_n}{\partial x^2} + \beta_2 X_n I_n - \gamma_2 Y_n,
        \end{aligned}
    \end{cases}
    \qquad t\in [0,T],\ x \in \mathbb{R},
\end{equation}
where $D_{1},\, D_2 >0$ denote the diffusion coefficients for hosts and vectors, respectively, assuming that diffusion rates are identical for all compartments for each species.

Finally, using the relations provided in~\eqref{eq:normalised_variables} to substitute $S_n = 1-I_n$ and $X_n = 1-Y_n$ into the original equations, the system~\eqref{eq:Spatial_n_Full} reduces to
\begin{equation}\label{eq:Spatial_n}
    \begin{cases}
        \begin{aligned}
            \frac{\partial I_n}{\partial t} &= D_1 \frac{\partial^2 I_n}{\partial x^2} + \beta_1 \left( 1- I_n \right) Y_n - \gamma_1 I_n,\\[2mm]
            \frac{\partial Y_n}{\partial t} &= D_2 \frac{\partial^2 Y_n}{\partial x^2} + \beta_2 \left( 1-Y_n \right) I_n - \gamma_2 Y_n,
        \end{aligned} 
    \end{cases}
    \qquad t\in [0,T],\, x \in \mathbb{R}.
\end{equation}

The inter-annual dynamics are governed by the survival of infected populations.
At the beginning of each year, the fractions of infected individuals, both hosts and vectors, are determined by the population size at the end of the previous year, adjusted by a specific survival probability (as infected). For the sake of simplicity, we use a linear survival, although one could assume a more complex rule without adding substantial difficulties. Therefore, the initial conditions of the system~\eqref{eq:Spatial_n} at the beginning of every year are modelled by the jump conditions
\begin{equation} \label{eq:IC_Spatial_n}
    \begin{cases}
        \begin{aligned}
            I_n(0, x)&=p_1 I_{n-1}(T, x),   &\text{if } n >1, \, x \in \mathbb{R},  \\[1mm]
            Y_n(0, x)&=p_2 Y_{n-1}(T, x),  &\text{if } n >1, \, x \in \mathbb{R}, 
        \end{aligned}
    \end{cases}
\end{equation}
where $p_1,\, p_2 \in (0, 1)$ denote the survival fractions of infected hosts and infected vectors, respectively, from one year to the next.

Finally, the equations will be completed by an initial condition 
\begin{equation*}
    \begin{aligned}
            I_{1}(0, x) &=I_0(x), & x \in \mathbb{R}, \\[1mm]
            Y_{1}(0, x) &=Y_0(x), & x \in \mathbb{R}.
    \end{aligned}
\end{equation*}

As a preliminary step to understanding the full spatial dynamics~\eqref{eq:Spatial_n}, we begin by investigating the seasonal non-spatial model.
Analogously to~\eqref{eq:Spatial_n}, we consider the system
\begin{equation} \label{eq:ODE_n}
\begin{cases}
    \begin{aligned}
        &I_n'(t) = \beta_1 \left( 1-I_n(t) \right) Y_n(t) - \gamma_1 I_n(t),   &t \in [0,T], \,  n \geq 1,\\[1mm]
        &Y_n'(t) = \beta_2 \left( 1-Y_n(t) \right) I_n(t) - \gamma_2 Y_n(t), & t \in [0,T], \, n \geq 1,            
    \end{aligned}            
\end{cases}
\end{equation}
together with the conditions that couple the different seasons
\begin{equation} \label{eq:ODE_couple}
    \begin{cases}
        \begin{aligned}
            &I_{n}(0) = p_1  I_{n-1}(T), & \quad n >1,\\[1mm]
            &Y_{n}(0) = p_2  Y_{n-1}(T),  & n >1,
        \end{aligned}            
    \end{cases}
\end{equation}
where $p_1,\, p_2 \in (0, 1)$, 
and the initial conditions $I_ {1}(0) = I_0$ and $Y_{1}(0) = Y_0$.

We prove the following theorem.
\begin{theorem} \label{teo:F_fixed_point}
     Let the set
    \begin{equation} \label{Def:Omega}
        \Omega = \left\{ \left( I, Y \right) \in \mathbb{R}^2 \mid 0 \leq I \leq 1, \quad 0 \leq Y \leq 1 \right\} = [0, 1] \times [0, 1],
    \end{equation}
    and $\Omega^*=\Omega \setminus \{(0,0)\}$.
    Consider the map $F \colon \Omega \to \Omega$, defined as
    \begin{equation} \label{Def:map_F}
        F(I_n^0, Y_n^0) =\left( p_1 I_n(T),  p_2 Y_n(T)\right),
    \end{equation}
    where $\left( I_n(t),  Y_n(t) \right)$ denotes the solution of system~\eqref{eq:ODE_n} starting from the initial condition $(I_n(0), Y_n(0))=(I_n^0, Y_n^0)$.
    If the spectral radius of the Jacobian at the origin satisfies $\rho (F'(0, 0))>1$, then $F$ admits a unique positive non-trivial fixed point $E_F=(I_F, Y_F) \in \Omega^*$ such that $F(E_F)=E_F$ and all solutions of system~\eqref{eq:ODE_n}--\eqref{eq:ODE_couple} with initial conditions $(I_0, Y_0) \in \Omega$, $I_0+Y_0>0$, are such that $(I_n(0), Y_n(0))$ converges to $E_F$ as $n \to \infty$.
    If $\rho (F'(0, 0))\leq1$, there are no positive non-trivial fixed points of $F$ and all solutions of system~\eqref{eq:ODE_n}--\eqref{eq:ODE_couple} with $(I_0,Y_0) \in \Omega$ are such that $(I_n(0),Y_n(0))$ converges to $E_0=(0,0)$ as $n \to \infty$.
\end{theorem}
The proof of the theorem is presented in  Section~\ref{section: Non-Spatial Model}.

Notice that by definition $(I_{n+1}(0),Y_{n+1}(0)) = F(I_{n}(0),Y_{n}(0))$. Thus, the existence of the positive fixed point of the map $F$ implies that system~\eqref{eq:ODE_n}--\eqref{eq:ODE_couple} admits a unique strictly positive periodic solution $(I^*(t), Y^*(t))$ with $(I_n(t), Y_n(t)) = (I^*(t), Y^*(t))$ for all $n \geq 1$, $t \in [0,T]$, where $(I^*(t), Y^*(t))$  is the solution of~\eqref{eq:ODE_n} starting from $E_F$. This positive fixed point (and the corresponding periodic solution) is crucial for studying the seasonal spatial model~\eqref{eq:Spatial_n}.
\begin{remark} 
    It may be reasonable to allow $p_1=0$ or $p_2=0$ (but not both), as the infection may overwinter in the hosts only, or in the vectors only.
    In that case, one would consider, instead of $F$, a one-dimensional map from the only non-zero component at the initial times of each season.
    All proofs would then be similar, but much simpler.
    
    Furthermore, while the boundary values $p_1=1$ or $p_2=1$ are mathematically admissible (and keep the domain $\Omega$ invariant), they correspond to the idealised absence of overwintering mortality or loss of infection.
    
    For these reasons, in the rest of the paper we will assume that $p_1,\, p_2 \in (0, 1)$.
\end{remark}
To present the following results, it is useful to introduce the standard partial ordering and component~-wise operations for vectors in $\Omega$.
\begin{notation}
    Let $(x_1, y_1),\, (x_2, y_2) \in \Omega$.
    We define:
    \begin{itemize}
        \item $(x_1, y_1) \leq (x_2, y_2)$ if and only if $x_1 \leq x_2$ and $y_1 \leq y_2$;

        \item $(x_1, y_1) < (x_2, y_2)$ if and only if $(x_1, y_1) \leq (x_2, y_2)$ and $(x_1, y_1) \neq (x_2, y_2)$;

        \item $(x_1, y_1) \ll (x_2, y_2)$ if and only if $x_1 < x_2$ and $y_1 < y_2$;
        \item $\max \{(x_1, y_1), (x_2, y_2)\} := (\max \{x_1, x_2\}, \max \{y_1, y_2\})$;
        
        \item$\min \{(x_1, y_1), (x_2, y_2)\} := (\min \{x_1, x_2\}, \min \{y_1, y_2\})$.
    \end{itemize}
\end{notation}
Let $u^j(\cdot), v^j(\cdot) \colon \mathbb{R} \to [0,1]$, $j=1,2$, be piecewise continuous functions, i.e. continuous everywhere except at a finite number of points in any bounded interval, where both left- and right-hand limits exist and are finite.
We define the component-wise relation $(u^1, u^2) \ll (v^1, v^2)$ if $(u^1(x), u^2(x)) \ll (v^1(x), v^2(x))$ for all $x \in \mathbb{R}$.

Furthermore, for any function $u = (u^1, u^2)$ and any interval $J \subset \mathbb{R}$, we define
\begin{equation*}
    \max_{x \in J} u(x) := \left( \max_{x \in J} u^1(x),   \max_{x \in J} u^2(x) \right)\quad \text{and} \quad
    \min_{x \in J} u(x) := \left( \min_{x \in J} u^
    1(x),   \min_{x \in J} u^2(x) \right).
\end{equation*}

\medskip
Following the framework established by~\citet{lui_biological_1989} and~\citet{li_spreading_2005}, we prove the existence of an asymptotic spreading speed $c^*$.
This result is summarised in the following theorem.
\begin{theorem} \label{teo:speed_c_star}
    Let $\mathcal{C}$ be the space of functions defined as
    \begin{equation} \label{Def:C_space}
        \mathcal{C}= \Big\{ u=(I, Y)\colon \mathbb{R}
        \to \Omega \mid u  \ \text{piecewise continuous} \Big\}.
    \end{equation}
    Assume $\rho (F'(0, 0))>1$ and let $u_n(x) \in \mathcal{C}$ denote the solution profile at the beginning of the $n$-th season, given by $u_n(x) = (I_n(x), Y_n(x))$.
    Then the seasonal spatial system~\eqref{eq:Spatial_n}--\eqref{eq:IC_Spatial_n} admits an asymptotic speed of propagation $c^*>0$ in the following sense: 
    \begin{enumerate}
        \item[a)] Assume that the initial condition $u_0 \in \mathcal{C}$ vanishes outside a bounded subset in $\mathbb{R}$.
        \begin{itemize}
            \item[1)] If $E_0 \leq u_0 \ll E_F$, then
            \begin{equation*}
                \forall \varepsilon>0, \quad \lim_{n \to \infty}  \max_{|x| \geq n(c^*+\varepsilon)} u_n(x) = E_0.
            \end{equation*}
           
           \item[2)] If $u_0 \in \mathcal{C}$ satisfies $E_0 < u_0 \leq E_F$, then
            \begin{equation*} 
                \forall \varepsilon \in (0, c^*), \quad \lim_{n \to \infty}  \min_{|x| \leq  n (c^*-\varepsilon)} u_n(x) = E_F.
            \end{equation*}
        \end{itemize}
    
        \item[b)] Assume that the initial condition $u_0$ is equal to $E_0$ for all sufficiently large $x$ and there exist positive constants $0 < \xi \leq \sigma <1$ such that $E_0 \leq u_0 \leq \sigma E_F$ for all $x \in \mathbb{R}$ and $u_0 \geq \xi E_F$ for all sufficiently negative $x \in \mathbb{R}$.
        Then, $\forall \varepsilon>0$
        \begin{equation*}
            \lim_{n \to \infty}  \max_{x \geq n(c^*+\varepsilon)} u_n(x) = E_0
        \end{equation*}
        and
        \begin{equation*} 
            \lim_{n \to \infty}  \min_{x \leq n(c^*-\varepsilon)} u_n(x) = E_F.
        \end{equation*} 

        \item[c)] For every $c \geq c^*$, system~\eqref{eq:Spatial_n}--\eqref{eq:IC_Spatial_n} admits a non-increasing travelling wave solution $u_n(x) = W(x - nc)$ connecting $W(-\infty) = E_F$ to $W(+\infty) = E_0$.
    \end{enumerate}
\end{theorem}
The qualitative behaviour established in Theorem~\ref{teo:speed_c_star} shows that the epidemic spreads from year to year with asymptotic propagation speed $c^*$.

In Section~\ref{section: Non-Spatial Model}, we proceed with the proof of Theorem~\ref{teo:F_fixed_point}, using the work by~\citet{hethcote_stability_1985}.
In Section~\ref{section: Spatial Model}, we present the proof of Theorem~\ref{teo:speed_c_star}, using the results from~\citet{li_spreading_2005} and~\citet{lui_biological_1989}.

\subsection{Seasonal model without spatial dependence} \label{section: Non-Spatial Model}
Our aim in this section is to prove Theorem~\ref{teo:F_fixed_point}, which establishes the existence and uniqueness of a fixed point in the seasonal non-spatial system~\eqref{eq:ODE_n}--\eqref{eq:ODE_couple}.

Within each active season, the dynamics are governed by the system~\eqref{eq:ODE_n}, which is well-known in the literature; following~\citet{brauer_mathematical_2008}, we recall some classical results.
The set $\Omega$, defined in~\eqref{Def:Omega}, is positively invariant under the flow of~\eqref{eq:ODE_n}.
Moreover, system~\eqref{eq:ODE_n} admits at most two equilibria in $\Omega$~\citep[Chapter~6]{brauer_mathematical_2019}: the disease-free equilibrium $E_0=(0, 0)$ and, if $\beta_1 \beta_2>\gamma_1 \gamma_2$, the endemic equilibrium 
\begin{equation} \label{eq:endemic_eq}
    \hat E= 
    \left( \frac{\beta_1 \beta_2 - \gamma_1 \gamma_2}{\beta_2(\beta_1+\gamma_1)}, \, 
     \frac{\beta_1 \beta_2- \gamma_1 \gamma_2}{\beta_1(\beta_2+\gamma_2)} \right).
\end{equation}

Following~\citet{wonham_comparative_2008} and~\citet{pugliese_personal_2026} (see~\citet{van_further_2008} and~\citet{diekmann_mathematical_2013} for the general procedure), one can define the basic reproductive number $\mathcal{R}_0$ as
\begin{equation*} 
    \mathcal{R}_0=\sqrt{\dfrac{\beta_1 \beta_2}{\gamma_1 \gamma_2}},
\end{equation*}
so that the endemic equilibrium $\hat E$
exists positive if and only if $\mathcal{R}_0>1$.
Moreover, the disease-free equilibrium $E_0$ is globally asymptotically stable if $\mathcal{R}_0\leq1$; otherwise $E_0$ is unstable.
The endemic equilibrium $\hat E$
is globally asymptotically stable whenever it exists ($\mathcal{R}_0>1$).

In order to analyse the discrete-time evolution of the seasonal system~\eqref{eq:ODE_n}, we now study the properties of the map $F \colon \Omega \to \Omega$ defined in~\eqref{Def:map_F}.

We will study the existence and uniqueness of a fixed point $E_F=(I_F, Y_F)$ for the map~$F$, that is, a point satisfying
\begin{equation*}
    F(E_F)=E_F.
\end{equation*} 

We simplify the representation of the system~\eqref{eq:ODE_n} by defining the vector of state variables as $u=(I, Y)$ and consequently $u_n=(I_n, Y_n)$ for each year $n\geq1$.
Then, we introduce the function $f$ to represent the reaction terms 
\begin{equation} \label{Def:f_function}
    f(u) = (f_1, f_2) ( u) = (\beta_1(1-I)Y-\gamma_1 I, \, \beta_2(1-Y)I-\gamma_2 Y),
\end{equation}
where $u=(I,Y)$.
Using this notation, the seasonal system~\eqref{eq:ODE_n}--\eqref{eq:ODE_couple} can be rewritten in the following compact form
\begin{equation} \label{eq:u_ODE_n}
    \begin{cases}
        \begin{aligned}
            &u_n'=f( u_n),  & t \in [0, T], \, n \geq 1, \\[1mm]
            &u_n(0)=Pu_{n-1}(T), & \quad  n>1,
        \end{aligned}    
    \end{cases}
\end{equation}   
where $P=\operatorname{diag}(p_1, p_2)$ is the diagonal matrix of the survival probabilities and $f$ is defined in~\eqref{Def:f_function}. System~\eqref{eq:u_ODE_n} will be completed by an initial condition $  u_1(0)=u_{0}.$

In this notation, one can rewrite the map $F: \Omega \to \Omega$ as $F(u_0)=Pu(T)$ where $u(t)$ is the solution of
\begin{equation}
    \label{simple_eq}
    u'(t) = f(u(t)),
\end{equation}
with $u(0)=u_0$.

This system has the following property.
\begin{proposition} \label{prop:cooperative_system}
    The ODE system~\eqref{simple_eq} is cooperative on $\Omega$.
\end{proposition}
\begin{proof}
    The off-diagonal entries of the Jacobian matrix satisfy
    \begin{equation*}
        \frac{\partial f_1}{\partial Y} = \beta_1(1-I) \geq 0 \quad \text{and} \quad \frac{\partial f_2}{\partial I} = \beta_2(1-Y) \geq 0.
    \end{equation*}
\end{proof}
To establish the existence and uniqueness of the fixed point for the map $F$, we adapt the result by~\citet[Theorem~2.1]{hethcote_stability_1985} to a bounded domain $\Omega$. 
Following~\citet{hethcote_stability_1985}, we introduce the concept of strict sublinearity for a map.
\begin{definition} \label{Def:strictly_sublinear}
    Let $F \colon \Omega \to \Omega$ be a continuous function.
    The map $F$ is said to be strictly sublinear on $\Omega$ if for any fixed $r \in (0, 1)$ and any $u \in \Omega^*$, there exists an $\varepsilon >0$ such that
    \begin{equation} \label{eq:F_sublinear}
        F(r u) \geq (1+\varepsilon)r F(u).
    \end{equation}
\end{definition}
The adapted fixed point result, based on~\citet[Theorem~2.1]{hethcote_stability_1985}, can be precisely formulated as follows.
\begin{theoremx} \label{teo:Hethcote_bounded}
    Let $F \colon \Omega_m \to \Omega_m$ be a continuous,  monotone non-decreasing, strictly sublinear function on $\Omega_m=[0,1]^m$, $m \geq 1$.
    Assume that $F(0)=0$, $F$ is differentiable at $0$, $F'(0)$ is irreducible and $F(1,\ldots,1) \ll (1,\ldots,1)$.
    Then, the map $F$ has
    no non-trivial fixed point on the boundary of $\Omega_m$. 
    Moreover, $F$ admits a positive non-trivial fixed point if and only if
    $\rho(F'(0))>1$.
    If there is a positive fixed point, then it is unique.
\end{theoremx}
Given that the proof requires only obvious modifications from that of Theorem~2.1 in~\citet{hethcote_stability_1985}, it is omitted for brevity. 
Applying Theorem~\ref{teo:Hethcote_bounded} to the map $F \colon \Omega \to \Omega$ defined in~\eqref{Def:map_F}, we will obtain  Theorem~\ref{teo:F_fixed_point}.
Hence, we need to show that the map $F$ satisfies the assumptions of Theorem~\ref{teo:Hethcote_bounded}.
This is summarised in the following lemma.
\begin{lemma} \label{Lemma:F_properties}
    The map $F \colon \Omega \to \Omega$ defined in~\eqref{Def:map_F} has the following properties: 
    \begin{itemize}
        \item[a)] $F$ is a continuous map on $\Omega$;
        \item[b)] $F$ is a monotone non-decreasing map on $\Omega$;
        \item[c)] $F(0, 0)=(0, 0)$;
        \item[d)] $F$ is strictly sublinear on $\Omega$;
        \item[e)]  There exists $F'(0, 0)$ and $F'(0, 0)$ is irreducible;
        \item[f)] $F(1,1) \ll (1,1)$.
    \end{itemize}
\end{lemma}
\begin{proof}
    \begin{itemize}
        \item[a)] It follows immediately from the continuous dependence on the initial conditions of the solutions of ODEs~\citep{seifert_evolutionary_2022}.
    
        \item[b)] Monotonicity means that for all $u^{1}(0), u^{2}(0) \in \Omega$ such that $u^{1}(0) \leq u^{2}(0)$, it follows that $F(u^{1}(0)) \leq F(u^{2}(0))$.
        Since $f$ defined in~\eqref{Def:f_function} is a quasi-monotone increasing function, by the comparison principle (see~\citet{smith_monotone_1995}) we obtain 
        \begin{equation*}
            u^{1}(t) \leq u^{2}(t), \quad \forall t \in [0, T].
        \end{equation*}
        Multiplying by the matrix $P = \text{diag}(p_1, p_2)$ with $p_1, p_2 \in (0, 1)$, we preserve the inequality and obtain
        \begin{equation*}
            F(u^{1}(0))=Pu^{1}(T) \leq Pu^{2}(T)=F(u^{2}(0)).
        \end{equation*}
   
        \item[c)] Obvious.
        
        \item[d)] Let $r \in (0, 1)$.
        
        From Lemma~\ref{Lemma:F_properties}c, we know that $F(0, 0)=(0,0)$, which makes the condition~\eqref{eq:F_sublinear} trivial if $u_0=E_0$.
        Therefore, we assume $u_0 > E_0$.
        Now let $u(t) = (I(t), Y(t))$ be the solution to system~\eqref{eq:u_ODE_n} with initial condition $u(0)=u_0$.
        By definition, $F(u_0)=P u(T)$.
        On the other hand, $F(ru_0)$ is obtained from $P \hat{u}(T)$, where $\hat{u}(t)$ is the solution of system~\eqref{eq:u_ODE_n} with initial condition $\hat u_0=ru_0$.
        We define an auxiliary function $w(t)=ru(t)$, which satisfies 
        \begin{equation*}
            w'(t)=r u'(t)=r f(u(t)),
        \end{equation*}
        with initial condition $w(0)=ru_0$.
        
        Since $r \in (0, 1)$  and $u(t) \gg E_0$, we obtain the following inequality 
        \begin{align*}
            f(w(t)) &= f(rI(t), rY(t)) \\[1mm]
            &= \left( \beta_1(1-rI) rY - \gamma_1  rI, \,  \beta_2(1-rY) rI - \gamma_2 rY \right) \\[1mm]
            & \gg r \left( \beta_1(1-I)Y - \gamma_1 I, \,  \beta_2(1-Y)I - \gamma_2 Y \right) \\[1mm]
            &= r f(u(t)) = w'(t),
        \end{align*}
        for all $t \in (0,T]$.
        This proves that $w(t)$ is a strict component-wise sub-solution for the system~\eqref{eq:u_ODE_n}.
        Therefore, since $\hat u(t)$ and $w(t)$ have the same initial condition $ru_0$, we can apply the strong comparison principle and it follows that $w(T) \ll \hat{u}(T)$.
        Due to the compactness of the state space, one can choose a sufficiently small $\varepsilon>0$ such that
        \begin{equation*}
            \begin{aligned}
                P\hat{u}(T)& \geq (1+\varepsilon)Pw(T)=(1+\varepsilon)rPu(T)\\
                \Rightarrow F(ru_0) & =P  \hat{u}(T) \geq (1+\varepsilon) r Pu(T)=(1+\varepsilon) rF(u_0).
            \end{aligned}
        \end{equation*}
        This proves that the map $F$ is strictly sublinear on $\Omega$, according to Definition~\ref{Def:strictly_sublinear}.	
   
        \item[e)] 
        The function $f$ defined in~\eqref{Def:f_function} is given by a vector of polynomials and is therefore continuously differentiable with respect to the state variables $(I, Y)$.
        Consequently, by the fundamental theorem on the differentiable dependence of solutions on initial conditions, the solution $u(t)$ is continuously differentiable with respect to its initial state.
        This implies that the map $F$ is continuously differentiable in a neighbourhood of the origin $(0, 0)$.
        The Jacobian matrix of $F$ at the origin is given by
        \begin{equation*} 
            F'(0, 0) = Pe^{AT},
        \end{equation*}
        where 
        \begin{equation} \label{Def:matrix_A}
            A = 
            \begin{pmatrix} 
                -\gamma_1 & \beta_1 \\[1mm] 
                \beta_2 & -\gamma_2     
            \end{pmatrix}.
        \end{equation}
        The matrix $A$ is Metzler (its off-diagonal entries $\beta_1, \beta_2$ are positive) and irreducible, which implies that $e^{AT}$ is a strictly positive matrix for any $T>0$.
        Since $p_1, p_2 \in (0,1)$, it follows that $F'(0,0)$ is strictly positive.
        A strictly positive $2 \times 2$ matrix is irreducible; thus $F'(0,0)$ is irreducible.

        \item[f)] Since $\Omega$ is positively invariant, $u(T) \leq (1,1)$ for the solution starting from $(1,1)$; hence $F(1,1) = Pu(T) \leq (p_1, p_2) \ll (1,1)$.
    \end{itemize}
\end{proof}   
Because of Lemma~\ref{Lemma:F_properties}, the function $F$ defined in~\eqref{Def:map_F} satisfies all assumptions of Theorem~\ref{teo:Hethcote_bounded}; hence, if the spectral radius of the linearised operator $\rho(F'(0,0)) \leq 1$, then the origin $(0,0)$ is the unique fixed point in $\Omega$, representing the extinction of the disease; if $\rho(F'(0,0))>1$, then the origin is unstable and there exists a unique, strictly positive fixed point $E_F=(I_F, Y_F) \in \Omega^*$.

Furthermore, the following proposition establishes that the positive fixed point $E_F$ is globally attractive within the set $\Omega^*$.
\begin{proposition} \label{prop:glob_attr}
    Assume $\rho(F'(0,0)) > 1$ and let $E_F \in \Omega^*$ be the unique positive fixed point of the map $F$ in $\Omega$.
    Then, $E_F$ is globally attractive for any initial condition $u_0 \in \Omega^*$.
\end{proposition}
\begin{proof}
    We can assume $u_0 \gg  E_0$.
    Indeed, if $u_0 > E_0$, $u_1 = F(u_0) \gg E_0$ and we could start the sequence from $n=1$.
    Since $u_0 \gg E_0$ and $E_F \gg E_0$, we can choose a real number $\alpha_1 \in (0, 1)$ such that $\alpha_1 E_F \leq u_0$.
    Since the map $F$ is monotone non-decreasing on $\Omega$ (Lemma~\ref{Lemma:F_properties}b), it follows, by induction, that for all $n \geq 1$
    \begin{equation} \label{eq:alpha_1_2}
        F^n(\alpha_1 E_F) \leq F^n(u_0).
    \end{equation}
    Let $\{x_n\}_{n\geq 0}$ be the sequence defined by $x_0=\alpha_1 E_F$ and $x_n=F^n(\alpha_1 E_F)$ for every $n \geq 1$.
    Since $\alpha_1 \in (0, 1)$, the strict sublinearity of the map $F$ (Lemma~\ref{Lemma:F_properties}d) implies that there exists an $\varepsilon>0$ such that
    \begin{equation*}
        x_1 = F(\alpha_1 E_F) \geq (1+\varepsilon) \alpha_1 F(E_F) = (1+\varepsilon) \alpha_1 E_F = (1+\varepsilon) x_0 \gg x_0.
    \end{equation*}
    Thus, $x_1 \gg x_0$.
    By the monotonicity of~$F$ (Lemma~\ref{Lemma:F_properties}b), it follows by induction that $x_{n+1} \gg x_n$ for all $n \geq 0$, which implies that the sequence $x_n$ is strictly increasing.
    Moreover, the monotonicity of~$F$ (Lemma~\ref{Lemma:F_properties}b) also yields $x_n=F^n(\alpha_1 E_F) \leq F^n(E_F)=E_F$, showing that the sequence $x_n$ is bounded above by $E_F$.
    Since the sequence $x_n$ is monotone and bounded above by $E_F$, it converges to a limit $\underline{u} \leq E_F$.
    Given that $\underline{u} \geq \alpha_1 E_F \gg  E_0$ and $E_F$ is the unique positive fixed point in $\Omega$, we conclude that $\underline{u}=E_F$.
    
    Similarly, since $u_0 \in \Omega$ and $u_0 \leq (1, 1)$. Therefore, let $\{y_n\}_{n \geq 0}$ be the sequence defined by $y_0=(1,1)$ and $y_n=F^n(1,1)$ for every $n \geq 1$.
    By the positive invariance of $\Omega$, $y_1 = F(1,1) \leq (1,1) = y_0$.
    By the monotonicity of $F$ (Lemma~\ref{Lemma:F_properties}b), the sequence $\{y_n\}_{n \geq 0}$ is strictly decreasing. Moreover, since $(1,1)\gg E_F$,
    \begin{equation*}
        y_n = F^n(1,1) \geq F^n(E_F)=E_F.
    \end{equation*}
    Hence $\{y_n\}$ is bounded below by $E_F$; thus it converges to a fixed point $\overline{u}\geq E_F$. The uniqueness of the positive fixed point implies $\overline{u}=E_F$.
    
    We then have
    $ x_n \leq F^n(u_0) \leq y_n$. We can then conclude that
    \begin{equation*}
        \lim_{n \to \infty} F^n(u_0) = \lim_{n \to \infty}x_n = \lim_{n \to \infty}y_n = E_F.
    \end{equation*}
    This holds for any $u_0 \in \Omega^*$ ($u_0 \not = E_0$), proving that the fixed point $E_F$ is globally attractive.
\end{proof}   
For completeness, we establish the explicit condition for the spectral radius $\rho(F'(0,0))$ to be greater than $1$ in the following proposition.
\begin{proposition} \label{prop:cond_rho}
    Let $F'(0, 0)=Pe^{AT}$ where $P=\operatorname{diag}(p_1, p_2)$ with $p_1, p_2 \in (0, 1)$ and $A$ is the matrix defined in~\eqref{Def:matrix_A}.
    The spectral radius satisfies $\rho (F'(0, 0))>1$ if and only if     
    \begin{equation} \label{eq:inequality_rho}
        \begin{aligned}
             &(p_1 - p_2)(\gamma_2 - \gamma_1)(e^{\lambda_1 T} - e^{\lambda_2 T}) + \sqrt{\Delta}(p_1 + p_2)(e^{\lambda_1 T} + e^{\lambda_2 T}) \\[3mm]
             &\hspace{2.5cm}>2 \sqrt{\Delta} p_1 p_2 e^{-(\gamma_1 + \gamma_2) T} + 2 \sqrt{\Delta},
        \end{aligned}
    \end{equation}
    where $\Delta = 4\beta_1\beta_2 + (\gamma_2 - \gamma_1)^2 > 0$ and $\lambda_{1,2} = \big[-(\gamma_1+\gamma_2) \pm \sqrt{\Delta}\,\big]/2$, with $\lambda_1 > \lambda_2$, are the real eigenvalues of the matrix $A$.
\end{proposition}
The proof of this proposition is reported in Appendix~\ref{App:Proof of Theorem prop:cond_rho}.

In conclusion, we have proved Theorem~\ref{teo:F_fixed_point} which establishes that if $\rho(F'(0, 0)) \leq 1$, the origin $E_0$ is the unique fixed point in $\Omega$.
Conversely, if $\rho(F'(0, 0))>1$, the map $F$ admits a unique fixed point $E_F \in \Omega^*$, satisfying $F(E_F)=E_F$.
Moreover, we have shown that $E_F$ is globally attractive for any initial condition $u_0 \in \Omega^*$.
Consequently, the existence and uniqueness of this fixed point $E_F$ for the discrete map $F$ corresponds to the existence of a unique, strictly positive periodic solution $u^*(t)$ for the system~\eqref{eq:u_ODE_n}.
The next section will focus on extending these results to the spatial case, incorporating diffusion terms to study the asymptotic speed of propagation for the resulting system.

\subsection{Seasonal spatial model} \label{section: Spatial Model}
In this section, we prove Theorem~\ref{teo:speed_c_star}, which establishes the existence of a speed of propagation $c^*$ for the spatial system~\eqref{eq:Spatial_n}.
We assume that the condition derived in the previous section holds, specifically $\rho(F'(0, 0))>1$ where the explicit formulation is given by the inequality~\eqref{eq:inequality_rho}.
This assumption implies that the disease-free equilibrium $E_0$ is unstable, a necessary condition for the infection to persist and spread spatially.

The theoretical framework for this study builds upon the work of~\citet{lui_biological_1989} and~\citet{li_spreading_2005}.
Their approach, originally developed for discrete-time growth models, is here adapted to our seasonal host--vector structure, following the idea of~\citet{lewis_spreading_2012} for a population model.

System~\eqref{eq:Spatial_n}--\eqref{eq:IC_Spatial_n} will be rewritten here as
\begin{equation} \label{eq:u_n_Spatial}
    \begin{cases}
        \begin{aligned}
            \frac{\partial u_n(t, x)}{\partial t} &= D \Delta u_n(t, x) + f( u_n(t, x)), & t \in [0, T], \, x \in \mathbb{R},\\[1mm]
            u_n{(0, x)} & =P u_{n-1}(T, x), & n>1,
        \end{aligned}
    \end{cases}
\end{equation}
where $n \geq 1$ represents the year index, $u_n=(I_n, Y_n)$, $D= \text{diag} (D_1, D_2)$ is the diagonal matrix of diffusion coefficients, the function $f$ is defined in~\eqref{Def:f_function}, $P=\operatorname{diag}(p_1, p_2)$ and  $u_1(0, x) = u_0(x)$.

Following the theoretical work by~\citet{lui_biological_1989}, we rewrite the spatial system~\eqref{eq:u_n_Spatial} as a discrete-time recursion
\begin{equation} \label{eq:Q_rec_u_n}
    u_{n+1}(0, \cdot)=Q[u_n(0, \cdot)],
\end{equation}
where the operator $Q=(Q_1, Q_2)$ is the operator on the space $\mathcal{C}$ defined in~\eqref{Def:C_space}, defined as the map that associates the initial state of the system~\eqref{eq:u_n_Spatial} at the beginning of year $n$ to the initial state at the beginning of year $n+1$.
More precisely, for $\phi \in \mathcal{C}$, let $R_t[\phi]$ denote the solution at time $t \in [0,T]$ of the reaction--diffusion equation $u_t = D u_{xx} + f(u)$ with initial condition $u(0,\cdot) = \phi$. Then
\begin{equation} \label{eq:Q_P_R}
    Q[\phi] = P\, \cdot \, R_T[\phi].
\end{equation}
\begin{remark} \label{remark2}
    If $\phi(x) \equiv \alpha \in \Omega$ is a constant, then $Q[\phi](x) \equiv F(\alpha)$ for all $x \in \mathbb{R}$, where the map $F$ is defined in~\eqref{Def:map_F}.
\end{remark}
In the following lemma, we present the main properties of the operator $Q$.
\begin{lemma} \label{Lemma:Q_properties}
    The operator $Q$ has the following properties:
    \begin{itemize}
        \item[a)] $Q$ maps $\mathcal{C}$ into itself, with $Q[E_0]=E_0$ and $Q[E_F]=E_F$;
        
        \item[b)] $Q$ is order-preserving (if  $u, v \in \mathcal{C}$ and $u \leq v$, then $Q[u] \leq Q[v]$);
        
        \item[c)] $Q$ commutes with the translation operator: $\mathcal{T}_y[Q[u]]=Q[\mathcal{T}_y[u]]$ for all $y \in \mathbb{R}$, where $\mathcal{T}_y[u](x)=u(x-y)$;
        
        \item[d)] $Q$ is continuous in the topology of uniform convergence on bounded subsets of $\mathbb{R}$;
        
        \item[e)] If $\alpha\in\Omega$ is a constant vector and $E_0 \ll \alpha \ll E_F$, then the iterates $Q^{(n)}[\alpha] \to E_F$ as $n \to \infty$; 
        
        \item[f)] If $\nu \in \Omega$ is a constant vector such that $E_0 \le \nu < E_F$ and $Q[\nu] = \nu$, then $\nu = E_0$.
    \end{itemize}
\end{lemma}
\begin{proof}
    \begin{itemize}
        \item[a)] Since $\Omega$ is positively invariant for the ODE system~\eqref{eq:ODE_n} and the diffusion matrix $D$ is diagonal, $\Omega$ is also an invariant region for the reaction--diffusion system~\citep[Theorem~5.17]{britton_reaction_1986}; hence $\mathcal{C}$ is positively invariant under the solution operator $R_t$.

        Furthermore, $P\, \cdot \, \Omega \subseteq \Omega$, so that $Q[\phi](x) = P\, \cdot \, R_T[\phi](x) \in \Omega$ for all $x \in \mathbb{R}$.
        The second part follows from Remark~\ref{remark2}, since $E_0$ and $E_F$ are fixed points of the map $F$ defined in~\eqref{Def:map_F}.

        \item[b)] Since the reaction term $f$ is cooperative on $\Omega$ by Proposition~\ref{prop:cooperative_system}, we can apply the comparison principle~\citep{britton_reaction_1986}.
        This implies that the solution flow preserves the partial ordering of the initial conditions in $\mathcal{C}$.
        Since $p_1, p_2 \in (0, 1)$, the operator $Q$ is consequently order-preserving on $\mathcal{C}$.

        \item[c)] Let $\mathcal{T}_y$ be the translation operator defined by $\mathcal{T}_y[u](x) = u(x-y)$.
        Since the diffusion coefficients and the reaction term $f$ in~\eqref{eq:Spatial_n} are independent of $x$,  system~\eqref{eq:u_n_Spatial} is spatially homogeneous.
        It follows that if $u(t, x)$ is a solution, then $v(t, x) = u(t, x-y)$ is also a solution with shifted initial data.
        Thus, the solution operator $R_T$ commutes with $\mathcal{T}_y$.
        Given that $Q$ is the composition of $R_T$ with a constant diagonal matrix $P=\operatorname{diag}(p_1, p_2)$, we have
        \begin{equation*}
            \begin{aligned}
                \mathcal{T}_y \Big[ Q[u_n] \Big] (x) &= 
                Q \Big[\mathcal{T}_y [u_n] \Big](x),
            \end{aligned}
        \end{equation*}
        for all $x, y \in \mathbb{R}$.

        \item[d)] 
         Let $\{u^{(j)}\}_{j \geq 0} \subset \mathcal{C}$ and $u \in \mathcal{C}$ be such that $u^{(j)} \to u$ uniformly on every compact subset $K$ of $\mathbb{R}$ as $j \to \infty$, then $R_T[u^{(j)}] \to R_T[u]$ uniformly on $K$ (\citet[Chapter~14]{smoller_shock_2012}). Thus the same holds for $Q[u^{(j)}] = P \, \cdot \, R_T[u^{(j)}] \to Q[u]$, as $j \to \infty$.
    
        \item[e)] The statement follows easily from Remark~\ref{remark2} and the fact that $E_F$ is globally attractive for system~\eqref{eq:u_ODE_n} by Proposition~\ref{prop:glob_attr}.

        \item[f)] Let $\nu$ be a constant vector satisfying $E_0 \leq \nu < E_F$ and $\nu = Q[\nu]$.
        By Remark~\ref{remark2}, since $\nu$ is a constant vector, $Q[\nu] = F(\nu)$.
        Therefore $\nu$ is a fixed point of the map $F$ in $\Omega$.
        Since $\nu < E_F$ and Theorem~\ref{teo:F_fixed_point} guarantees that $F$ has no non-trivial fixed point other than $E_F$ on $\Omega^*$ and no non-trivial fixed point on the boundary of $\Omega$, we conclude that $\nu = E_0$.
    \end{itemize}
\end{proof}
By applying the properties established in Lemma~\ref{Lemma:Q_properties}, we can apply Theorem~3.1 in~\citet{lui_biological_1989} to our model for $x \in \mathbb{R}$ to prove the following theorem, which constitutes the first part of point a) of Theorem~\ref{teo:speed_c_star}.
\begin{theorem} \label{teo:E_0}
    Assume that the initial condition $u_0 \in \mathcal{C}$ vanishes outside a bounded subset in $\mathbb{R}$.
    There exists a propagation speed $c^*>0$ such that, if $u_0 \ll E_F$, then
    \begin{equation} \label{eq:limsup_E_0}
        \forall \varepsilon>0, \quad \lim_{n \to \infty}  \max_{|x| \geq n(c^*+\varepsilon)} u_n(x) = E_0.
    \end{equation} 
\end{theorem}
\begin{proof}
    The proof follows as a direct consequence of~\citet[Theorem~3.1]{lui_biological_1989}.
    By Lemma~\ref{Lemma:Q_properties}, we have established that the operator $Q$ satisfies all the necessary conditions on the function space $\mathcal{C}$.
    Furthermore, assuming that the initial condition $u_0 \in \mathcal{C}$ is compactly supported and bounded strictly below the positive equilibrium ($u_0 \ll E_F$), all the hypotheses of Theorem~3.1 in~\citet{lui_biological_1989} are satisfied.
    Consequently, we derive that 
    \begin{equation*}
        \forall \varepsilon>0, \quad \limsup_{n \to \infty}  \max_{|x| \geq n(c^*+\varepsilon)} u_n(x) = E_0.
    \end{equation*}
    Finally, applying Remark~3.1 in~\citet{lui_biological_1989}, we can replace the $\limsup$ with the full limit and~\eqref{eq:limsup_E_0} follows.
\end{proof}
The second part of point a) of Theorem~\ref{teo:speed_c_star}, which establishes the convergence to the fixed point within the propagation set, is based on~\citet[Theorem~3.2 and Proposition~3.3]{lui_biological_1989} for $x \in \mathbb{R}$.
First, we introduce a lemma that establishes the additional properties of the operator~$Q$ that are necessary.
\begin{lemma} \label{Lemma:Q_properties2}
    The operator $Q$ has the following additional properties:
    \begin{enumerate}
        \item[g)] there exists a constant vector $\zeta$, with $E_0 \ll \zeta \ll E_F$ such that $\zeta \leq Q[\zeta]$ and $Q^{(n)} [\zeta] \to E_F$ as $n \to \infty$;

        \item[h)] 
            $Q[\theta u] \geq \theta Q[u]$ 
        for all $0 \leq \theta \leq 1$ and all $u \in \mathcal{C}_{E_F}$, where 
        \begin{equation} \label{def:C_E_F}
            \mathcal{C}_{E_F}= \{ u \colon \mathbb{R} \to [0, I_F] \times [0, Y_F] \mid u \ \text{piecewise continuous} \};
        \end{equation}

        \item[i)] if $u_0 \gg E_0$ on a set of positive measure in $\mathbb{R}$, then the iterates $u_n=Q^{(n)}[u_0] \gg E_0$ on an expanding interval $[-r_n, r_n]$, with the radius $r_n \to \infty$ as $n \to \infty$;

        \item[j)] there exists a sequence of constant vectors $\{ v_j \}_{j \geq0}$ such that $E_F \ll v_j \ll(1, 1)$, where $v_j \to (1, 1)$ as $j \to \infty$ and $Q^{(n)}[v_j] \to E_F$ as $j \to \infty$.
    \end{enumerate}
\end{lemma}
\begin{proof}
    \begin{itemize}
        \item[g)] Let $\zeta = r E_F$ for some $r \in (0,1)$, so that $E_0 \ll \zeta \ll E_F$.
        By Remark~\ref{remark2}, $Q[\zeta] = F(\zeta) = F(rE_F) \geq rF(E_F) = rE_F = \zeta$.
        Thus, the convergence $Q^{(n)}[\zeta] \to E_F$ follows from the global attractivity of $E_F$ established in Proposition~\ref{prop:glob_attr}.
        
        \item[h)] Let $\theta \in [0, 1]$.
        Let $u(t,x)$ be the solution of the system~\eqref{eq:u_n_Spatial} with initial condition $u_0 \in \mathcal{C}_{E_F}$ and let $\hat{u}(t,x)$ be the solution of the system~\eqref{eq:u_n_Spatial} with initial condition $\hat{u}_0=\theta u_0$.
        We define the auxiliary function $v(t, x)=\theta u(t,x)$.
        From Lemma~\ref{Lemma:F_properties}, we can derive that $f(\theta u) \geq \theta f(u)$ for all $\theta \in [0,1]$ and $u \in \Omega$.
        This implies 
        \begin{equation*}
            \frac{\partial v}{\partial t} - Dv_{xx}= \theta \left( \frac{\partial u}{\partial t} -Du_{xx}\right)= \theta f(u) \leq f(\theta u) = f(v).
        \end{equation*}
        Hence, $v(t, x)=\theta u(t,x)$ is a sub-solution of the system~\eqref{eq:u_n_Spatial} with initial data $\theta u_0$.
        Since $\hat u(t,x)$ is the solution with initial value $\theta u_0$, by the comparison principle, we have
        \begin{equation*}
            \hat{u}(t,x) \geq v(t, x) = \theta u(t, x), \quad \forall t \in [0, T], \, x \in \mathbb{R}.
        \end{equation*}
        Evaluating at time $T$ and applying the definition of the operator $Q$, we conclude
        \begin{equation*}
            Q[\theta u_0] = Q[\hat{u}_0] = P \, \cdot \, \hat{u}(T, x) \geq \theta P \, \cdot \,  u(T,x) = \theta Q[u_0].
        \end{equation*}

       \item[i)] If $u_0 \gg E_0$ on a set of positive measure in $\mathbb{R}$, then $R_t[u_0] \gg E_0$ for any $t > 0$; thus, by~\eqref{eq:Q_P_R}, the  operator $Q$ has the same property, so that the first iterate $u_1 = Q[u_0]$ is strictly greater than $E_0$ on any $x \in \mathbb{R}$.
       The thesis holds for any $n$ on $\mathbb{R}$, and thus on any compact $[-r_n,r_n]$.
 
        \item[j)] Let $\{\lambda_j\}_{j \geq 0} \subset (0,1)$ be a sequence with $\lambda_j \to 1$ as $j \to \infty$.
        We define the constant vectors
        \begin{equation*}
            v_j=\lambda_j (1,1)+(1-\lambda_j)E_F, \quad j \geq 0.
        \end{equation*} 
        By construction, we have $E_F \ll v_j \ll (1, 1)$ and $v_j \to (1, 1)$ as $j \to \infty$.
        Since $v_j$ is a constant vector and $E_F$ is the unique positive attractive fixed point for the map $F$ in $\Omega$, the sequence $Q^{(n)}[v_j] = F^{(n)}(v_j) \to E_F$ as $n \to \infty$ and $\forall j \geq 0$.
    \end{itemize}                       
\end{proof}
By applying the properties established in Lemma~\ref{Lemma:Q_properties2}, we can apply Theorem~3.2 and Proposition~3.3 in~\citet{lui_biological_1989} to our model, which constitutes the point b) of the first part of Theorem~\ref{teo:speed_c_star}.
\begin{theorem} \label{teo:E_F_b}
    Let $c^*$ be as in Theorem~\ref{teo:E_0}.
    Assume that the initial condition $u_0 \in \mathcal{C}$ satisfies $E_0 < u_0 \leq E_F$. Then
    \begin{equation} \label{eq:lim_E_F}
        \forall \varepsilon \in (0, c^*), \quad \lim_{n \to \infty}  \min_{|x| \leq  n (c^*-\varepsilon)} u_n(x) = E_F.
    \end{equation}
\end{theorem}
\begin{proof}
    By Lemma~\ref{Lemma:Q_properties2}, Theorem~3.2 and Proposition~3.3 in~\citet{lui_biological_1989}, we first obtain 
    \begin{equation*}
        \liminf_{n \to \infty} \min_{|x| \leq n(c^*-\varepsilon)} u_n(x) \geq E_F, \quad \forall \varepsilon \in (0, c^*).
    \end{equation*}
    Since $u_0 \leq E_F$, we have $u_n(x) \leq E_F$ for all $n \geq 0$ and $x \in \mathbb{R}$. 
	Combining this upper bound with the lower bound given by the $\liminf$, we conclude that the full limit~\eqref{eq:lim_E_F} holds.
\end{proof}
\begin{remark}
    The framework of~\citet{lui_biological_1989} also covers the initial conditions that satisfy $u_0 \geq E_F$. 
	However, this requires an additional condition on the operator $Q$, which we were not able to verify. This is then left as an open problem.
    
	Assuming $u_0 \geq E_F$ describes a situation where the infection has an extremely high prevalence (above $E_F$) at the initial time, which is less relevant from a biological point of view. 
    
	Instead, we are interested in investigating how the infection propagates in an uninfected population starting from a small localised initial outbreak.
\end{remark}

Part 2) of Theorem~\ref{teo:speed_c_star}, which concerns the case in which, roughly speaking, the initial conditions are positive only in a left half-line, is proved in the following theorem, based on Theorem~2.1 in~\citet{li_spreading_2005} for $x \in \mathbb{R}$.
In the following lemma, we verify the additional property of the operator $Q$.
\begin{lemma}\label{Lemma:Q_properties3} 
    The operator $Q$ has the following property:
    \begin{itemize}
        \item[k)] every sequence $\{v_j\}_{j \geq 0} \subset \mathcal{C}_{E_F}$, where $\mathcal{C}_{E_F}$ is defined in~\eqref{def:C_E_F}, has a subsequence $\{v_{j_k}\}$ such that $Q[v_{j_k}]$ converges uniformly on every bounded subset of $\mathbb{R}$.
    \end{itemize}
\end{lemma}
The proof follows from an application of Ascoli--Arzelà theorem~\citep[Theorem~1.5]{miller_ordinary_2014} and is reported in Appendix~\ref{App:Proof of Lemma Q_properties3}.
We can then apply Theorem~2.1 in~\citet{li_spreading_2005} to our model for $x \in \mathbb{R}$ to prove the following theorem, which constitutes the part 2) of Theorem~\ref{teo:speed_c_star}.
\begin{theorem} \label{teo:E_F_a}
    Let $c^*$ be as in Theorem~\ref{teo:E_0}.
    Assume that the initial condition $u_0$ is equal to $E_0$ for all sufficiently large $x$ and there exist positive constants $0 < \xi \leq \sigma <1$ such that $E_0 \leq u_0 \leq \sigma E_F$ for all $x$ and $u_0 \geq \xi E_F$ for all sufficiently negative $x$.
    Then, $\forall \varepsilon>0$
    \begin{equation*}
        \lim_{n \to \infty}  \max_{x \geq n(c^*+\varepsilon)} u_n(x) = E_0
    \end{equation*}
    and
    \begin{equation*} 
        \lim_{n \to \infty}  \min_{x \leq n(c^*-\varepsilon)} u_n(x) = E_F.
    \end{equation*}   
\end{theorem}
Finally, under the same assumptions, Theorem~3.1 in~\citet{li_spreading_2005} guarantees that for any speed $c \geq c^*$, the system admits a non-increasing travelling wave solution of the form $u_n(x) = W(x - nc)$. 
By definition, this wave connects the fixed point $W(-\infty) = E_F$ to the disease-free equilibrium $W(+\infty) = E_0$. 
This concludes the proof of Theorem~\ref{teo:speed_c_star}.

We now aim at providing an estimate for the asymptotic speed of propagation $c^*$.
To do so, we recall Theorem~3.4 and Theorem~3.5 in~\citet{lui_biological_1989}, which we reformulate here to adapt them to the case of a one-dimensional spatial domain.
\begin{theoremx}[Theorems~3.4 and 3.5~\citep{lui_biological_1989}] \label{teo:Theorem_Lui_speed_approx}
    Let $m^{sr}(\mathrm{d}x)$, $s,r=1,2$ be bounded non-negative measures on $\mathbb{R}$ such that
    \begin{itemize}
        \item the integrals
        \begin{equation*}
            b^{sr} (\mu) = \int e^{\mu x} m^{sr}(\mathrm{d}x), \quad s,r=1,2,
        \end{equation*} 
        are finite for all $\mu \in \mathbb{R}$;
        
        \item  for all $u \in \mathcal{C}_{E_F}$ (defined in~\eqref{def:C_E_F})
        \begin{equation} \label{eq:Q_upper_bound}
            Q^s [u] (x) \leq \sum_{r=1}^2 \int u^r(x-y) m^{sr}(\mathrm{d}y), \quad s=1,2;
        \end{equation}
        
        \item for any $\delta >0$, there exists a positive vector $\varepsilon=(\varepsilon_1, \varepsilon_2) \gg E_0$ such that 
        \begin{equation} \label{eq:Q_lower_bound}
            Q^s [u] (x) \geq (1-\delta)\sum_{r=1}^2 \int u^r(x-y) m^{sr}(\mathrm{d}y), \quad s=1,2, 
        \end{equation}
        for all $u \in \mathcal{C}_{\varepsilon} = \{ u \colon \mathbb{R} \to [0, \varepsilon_1] \times [0, \varepsilon_2] \mid u \ \text{piecewise continuous} \}$.
    \end{itemize}
    Assume furthermore that the matrix $B_0=[b^{sr}(0)]_{s,r=1,2}$ is irreducible.
    
    Then, for every $\mu \in \mathbb{R}$, the matrix $B_\mu = [b^{sr}(\mu)]_{s,r=1,2}$ is irreducible and has a positive principal eigenvalue $\lambda(\mu)$, and the function $\mu \mapsto \ln \lambda(\mu)$ is convex.
    If, in addition, $\lambda(0) > 1$, then
    \begin{equation} \label{eq:approx_c_star}
        c^* = \inf_{\mu>0}  \left\{ \dfrac{1}{\mu} \ln(\lambda(\mu)) \right\}.
    \end{equation}
\end{theoremx}
Based on Theorem~\ref{teo:Theorem_Lui_speed_approx}, we verify that conditions~\eqref{eq:Q_upper_bound} and~\eqref{eq:Q_lower_bound} hold for  $Q$ defined in~\eqref{eq:Q_P_R}, and we deduce that formula~\eqref{eq:approx_c_star} applies to system~\eqref{eq:u_n_Spatial}.
In particular, we can prove the following theorem.
\begin{theorem} \label{teo:c_star_approx}
    Let $T>0$ and let $P = \operatorname{diag}(p_1, p_2)$ with $p_1, p_2 \in (0, 1)$.
    For $s,r=1,2$, define the kernel functions
    \begin{equation*}
        k_{sr}(z) := \frac{1}{2\pi} \int_{\mathbb R} e^{i\omega z} \left[e^{M(\omega) T}\right]_{sr} \,\mathrm{d} \omega,
    \end{equation*}
    where $M(\omega)$ is the matrix associated with the linear spatial operator
    \begin{equation*}
        M(\omega)=
        \begin{pmatrix}
            -D_1 \omega^2 - \gamma_1 & \beta_1\\[1mm]
            \beta_2 & -D_2 \omega^2 - \gamma_2
        \end{pmatrix},
        \qquad D_i>0, \quad  \beta_i,\gamma_i >  0.
    \end{equation*}
    Let $m_{sr}(\mathrm{d}x):=p_s k_{sr}(x) \,\mathrm{d}x$ be the associated bounded non-negative measures on $\mathbb{R}$.
    Then, the operator $Q$ satisfies conditions~\eqref{eq:Q_upper_bound} and~\eqref{eq:Q_lower_bound} of Theorem~\ref{teo:Theorem_Lui_speed_approx}.
    Furthermore, the matrix $B_\mu = [b_{sr}(\mu)]_{s,r=1,2}$ is well-defined and finite for all $\mu \in \mathbb{R}$
    and has a dominant positive eigenvalue $\lambda(\mu) = \rho(B_\mu)$.
    Consequently, the minimal wave speed $c^*$ of system~\eqref{eq:u_n_Spatial} satisfies the equation~\eqref{eq:approx_c_star}.
\end{theorem}
The proof can be found in Appendix~\ref{App:Proof of teo c_star_approx}.

\section{Numerical simulations} \label{section: Numerical Simulation}
In this section, we present a series of numerical simulations to illustrate the theoretical results established in Sections~\ref{section: Non-Spatial Model} and~\ref{section: Spatial Model}.

The numerical solution of system~\eqref{eq:Spatial_n} is obtained via a finite difference scheme, employing a forward Euler method in time combined with central differences in space~(\citet[Section~9.4]{arendt_partial_2023} and~\citet{ames_numerical_2014}), restricting the domain to an interval $[0,L]$. At the boundaries, homogeneous Neumann (zero-flux) boundary conditions are imposed. The state at the end of each active season is then used as the initial condition for the following year, after applying the inter-seasonal survival pulse as prescribed by~\eqref{eq:IC_Spatial_n}.

We stress that the model is not intended to provide a quantitatively accurate description of the disease dynamics, but rather to illustrate the qualitative behaviour predicted by the theory.
The host recovery rate $\gamma_1=1.2 \text{ month}^{-1}$ corresponds to an average infectious period of around 0.8 months, while the vector mortality rate is set to $\gamma_2 = 0.6 \text{ month}^{-1}$. The host infection rate $\beta_1 = 1.4 \text{ month}^{-1}$ and the vector infection rate $\beta_2 = 1.8 \text{ month}^{-1}$ are chosen to produce a basic reproductive number $\mathcal{R}_0 = \sqrt{\beta_1\beta_2/(\gamma_1\gamma_2)} \approx1.8708 > 1$.

The length of the active epidemic phase, representing the warm season during which environmental temperatures permit vector breeding and viral replication, is set to $T=4$ months (May--August). Winter survival fractions are set to $p_1 = 0.2$ and $p_2 = 0.3$.
For the chosen parameter set, the spectral radius is $\rho(F'(0,0)) \approx 4.54 > 1$, so that condition~\eqref{eq:inequality_rho} is satisfied.
Therefore, Theorem~\ref{teo:F_fixed_point} is applicable and guarantees the existence of a positive fixed point $E_F$, together with the existence of a spreading speed $c^*$, as shown in Section~\ref{section: Spatial Model}.

The spatial spread of the epidemic is governed by the diffusion coefficients $D_1$ and $D_2$, which have been scaled to reflect the different movements of the two species.
Namely, the avian diffusion coefficient, $D_1$, is set to $10$ $\text{km}^2 \text{month}^{-1}$, while the mosquito diffusion coefficient has been chosen as $D_2 = 0.1$ $\text{km}^2   \text{month}^{-1}$. This reflects the large difference in mobility between birds that are capable of traversing significant distances, possibly acting as the primary vehicle for the long-range geographic dispersal of the infection~\citep{maidana_spatial_2009}, while mosquitoes usually remain within a few hundred metres of their natal aquatic breeding sites~\citep{ciota_dispersal_2012, bisanzio_spatio_2011}.
 
The full set of parameter values is summarised in Table~\ref{tab:param}.
\begin{table}
\caption{Parameters used for numerical simulations.}
    \label{tab:param}
    \centering
    \begin{tabular}{@{} c l c l @{} }
        \toprule
        Symbol & Description & Value & Unit \\
        \midrule       
        $\beta_1$  & Host transmission rate (vector to host)   & $1.40$ & $\text{month}^{-1}$ \\
        $\gamma_1$ & Host recovery rate                        & $1.20$ & $\text{month}^{-1}$ \\        
        $p_1$      & Seasonal host survival probability       & $0.20$ & -- \\
        $D_1$      & Host diffusion coefficient                & $10.00$ & $\text{km}^2   \text{month}^{-1}$ \\
        $\beta_2$  & Vector transmission rate (host to vector) & $1.80$ & $\text{month}^{-1}$ \\
        $\gamma_2$ & Vector mortality rate                     & $0.60$ & $\text{month}^{-1}$ \\
        $p_2$      & Seasonal vector survival probability     & $0.30$ & -- \\
        $D_2$      & Vector diffusion coefficient              & $0.10$ & $\text{km}^2   \text{month}^{-1}$ \\
        $\bar I_0$      & Initial infected hosts fraction            & $0.03$ & -- \\
        $\bar Y_0$      & Initial infected vectors fraction          & $0.05$ & -- \\
        $T$ & Active season duration & $4$    & $\text{months}$ \\
        $N$ & Number of years & $50$ & --\\
        $L$ & Domain length & $1000$& $\text{km}$\\
        \bottomrule
    \end{tabular} 
   
\end{table}

\begin{figure}
    \centering        
    \includegraphics[width=0.9\textwidth]{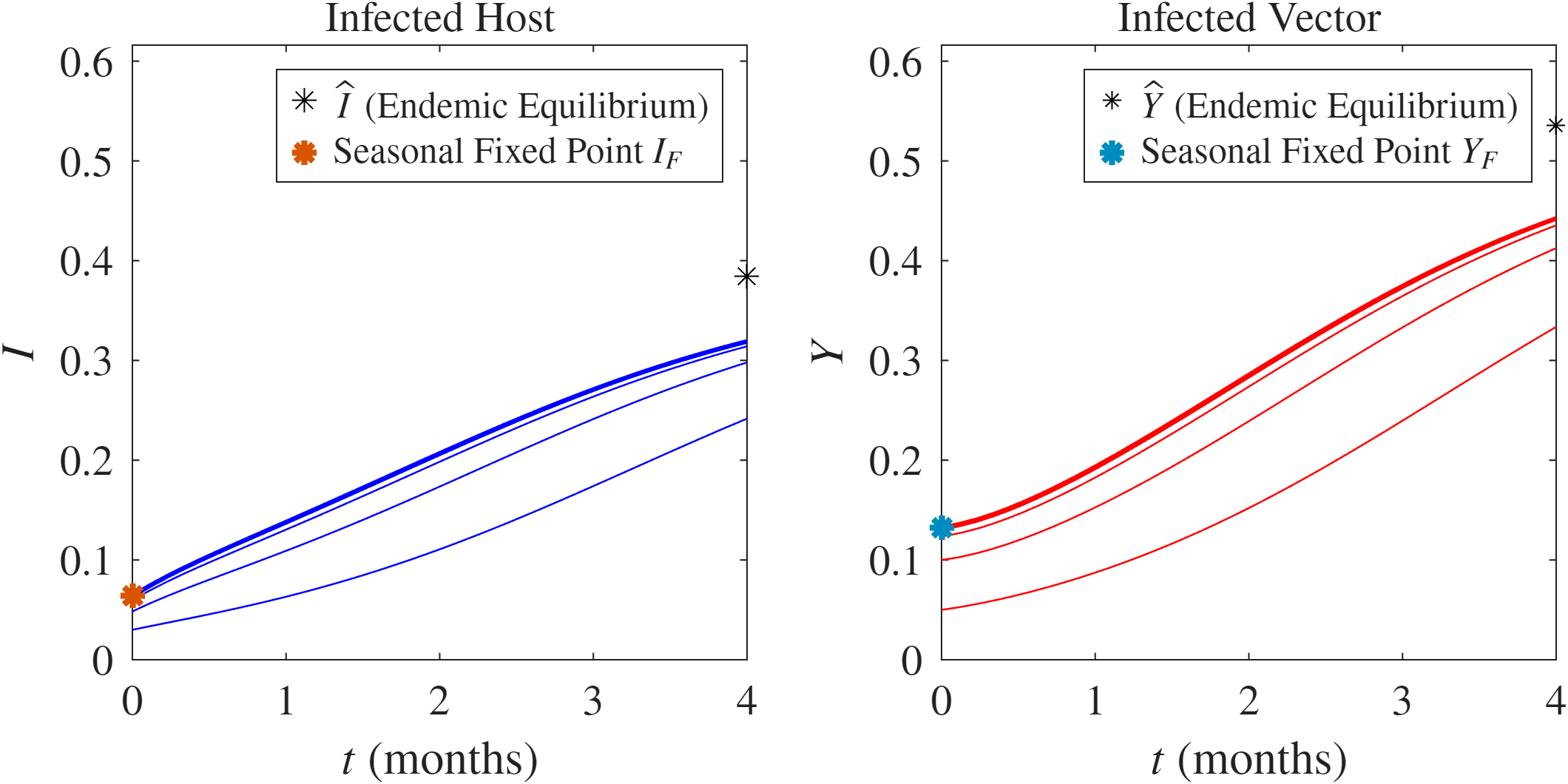}
    \caption{
        Seasonal dynamics of infected hosts $I$ (left panel, blue lines) and infected vectors $Y$ (right panel, red lines), over one season $t \in [0, T]$.
        The initial conditions for this simulation are fixed at $(I_0, Y_0) = (0.03, 0.05)$.
        All trajectories converge to the fixed point $E_F = (0.0638, 0.1327)$, marked by the orange star (left panel) and the cyan star (right panel).
        The black asterisk denotes the continuous endemic equilibrium $\hat E=(0.3846, 0.5357)$ defined in~\eqref{eq:endemic_eq}.
    }
    \label{fig:Seasonal_Fixed_Point_Iteration_A}
\end{figure}

Figure~\ref{fig:Seasonal_Fixed_Point_Iteration_A} illustrates the seasonal dynamics of the infected hosts and the infected vectors in the non-spatial seasonal model~\eqref{eq:u_ODE_n} over each season $t \in [0, T]$.
In the left panel, the blue lines show the yearly evolution of infected hosts $I$, while the right panel shows the corresponding dynamics of infected vectors $Y$ in red.
The trajectories are computed by iterating the map $F$ defined in~\eqref{Def:map_F} in which the intra-seasonal dynamics are obtained by solving numerically system~\eqref{eq:u_ODE_n} over a fixed transmission period of duration $T$.
Both compartments converge to a bold line corresponding, at the beginning of each season ($t = 0$), to the fixed point $E_F = (I_F, Y_F)\approx (0.0638, 0.1327)$ of map $F$, marked by the orange and cyan stars, respectively.
This behaviour illustrates the existence and uniqueness of the positive fixed point established in Theorem~\ref{teo:F_fixed_point}.

When considering the spatial model~\eqref{eq:Spatial_n}, Theorem~\ref{teo:speed_c_star} establishes the existence of a characteristic speed of propagation $c^*$ that governs the periodic dynamics of the system.
We consider the initial distributions to be chosen as sigmoid functions centred at~$x=L/6$, modelling a scenario where the infection is initially confined to the left portion of the domain and decays smoothly to zero towards the right
\begin{equation*}
    \begin{cases}
        \begin{aligned}
            I_0(x)&=\frac{\bar I_0}{1+\exp\left(\frac{x-L/6}{0.5}\right)}, \\[1mm]
            Y_0(x)&=\frac{\bar Y_0}{1+\exp\left(\frac{x-L/6}{0.5}\right)},
        \end{aligned}
    \end{cases}
    \quad x \in [0, L],
\end{equation*}
where $L=1000$ is the total domain length, while $\bar I_0$ and $\bar Y_0$ are the maximum initial densities of infected hosts and vectors, respectively, with values as reported in Table~\ref{tab:param}.

\begin{figure}
    \centering        
    \includegraphics[width=0.8\textwidth]{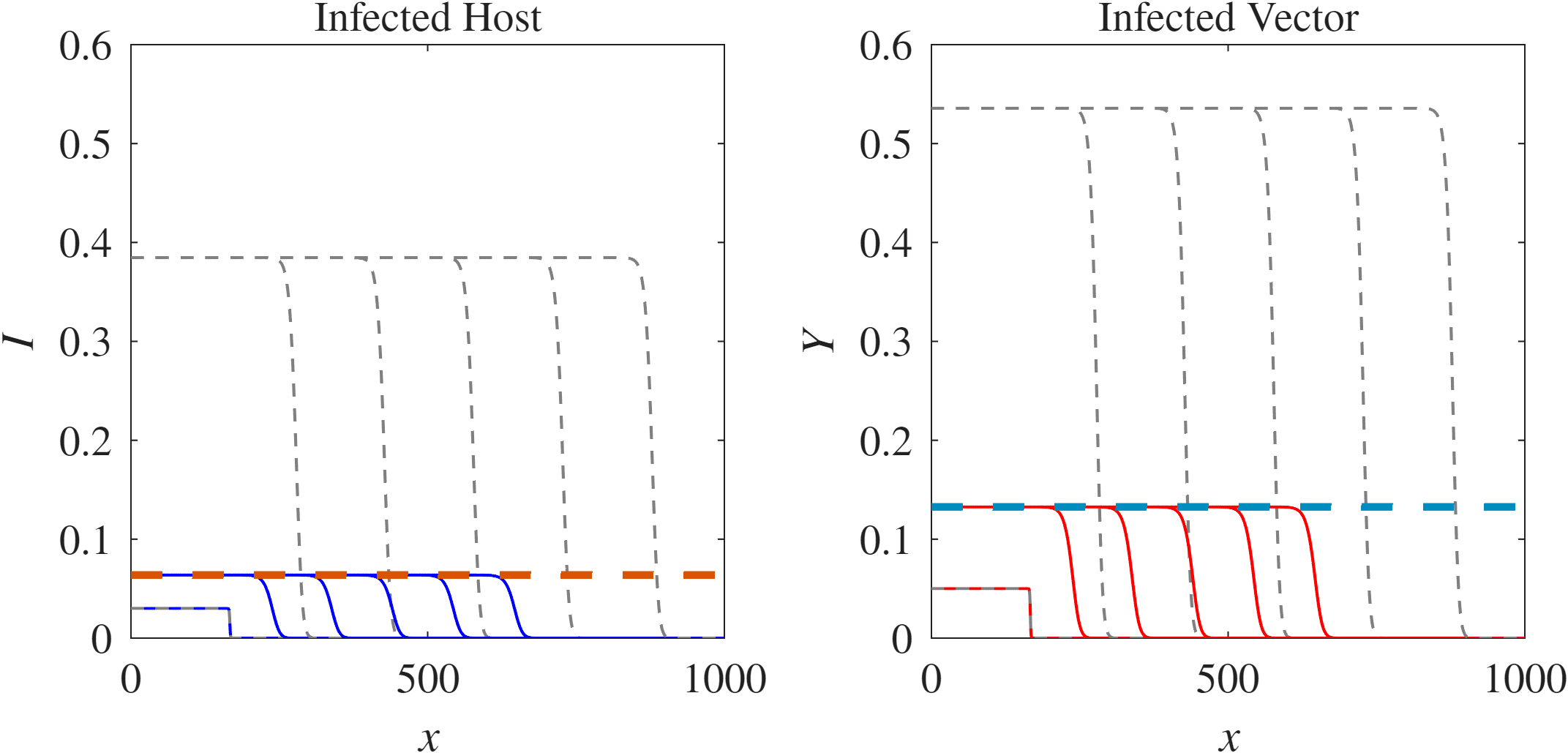}
    \caption{Spatial profiles of infected hosts $I$ (left panel, blue curves) and infected vectors $Y$ (right panel, red curves) over the spatial domain $x \in [0, 1000]$ at the beginning of each season $t = 0$.
    The coloured dashed horizontal lines indicate the seasonal fixed point $E_F$, while the grey dashed lines represent the travelling wave solutions of the classical autonomous case for both populations.}
    \label{fig:Seasonal_Spatial_Evolution_T_fig_A}
\end{figure}

\begin{remark}
    The initial conditions described above have been chosen to represent case b) of Theorem~\ref{teo:speed_c_star}. Notice that the theorem considers an unbounded spatial domain and, in case b), an initial condition identically equal to 0 for $x$ sufficiently large. On the other hand, in the simulations the domain is $[0, L]$ and the initial conditions are strictly positive on the whole domain.

    However, the functions have a sigmoidal shape, being close to $\bar I_0$ or $\bar Y_0$ in an interval near 0 and close to 0 for $x$ towards $L$, with a sharp transition between the two intervals (see the initial conditions in Figure~\ref{fig:Seasonal_Spatial_Evolution_T_fig_A}). By choosing $L$ large enough and having a large region to the right where the initial conditions are practically 0, the observed numerical behaviour appears as a good approximation of the theoretical predictions.

    In the Supplementary file, we show the results for initial conditions of Gaussian type centred near the centre of the interval $[0,L]$. This constitutes an approximation of case a) of Theorem~\ref{teo:speed_c_star}, in which the initial condition has bounded support, while the domain is unbounded.
\end{remark}

Figure~\ref{fig:Seasonal_Spatial_Evolution_T_fig_A} illustrates the spatial profiles of infected hosts $I$ (blue curves) and infected vectors $Y$ (red curves) at the beginning of each season (at time $t = 0$) for $n \geq 1$.
The profile of the front indicates an approximately constant speed, consistent with the existence of a propagation speed~$c^*$ established in Theorem~\ref{teo:E_0}.

For comparison, we also consider the classical autonomous case corresponding to system~\eqref{eq:Spatial_n} with $p_1=p_2=1$. We plot its standard travelling wave solutions as grey dashed lines, which, over the active season $t \in [0, T]$, represent the rigid spatial profile connecting the endemic equilibrium $\hat E$ to the disease-free state $E_0$.
Furthermore, the coloured dashed horizontal lines mark the seasonal fixed point~$E_F$.

\begin{figure}
    \centering
    \begin{minipage}{0.48\textwidth}
        \centering
        \includegraphics[width=\linewidth]{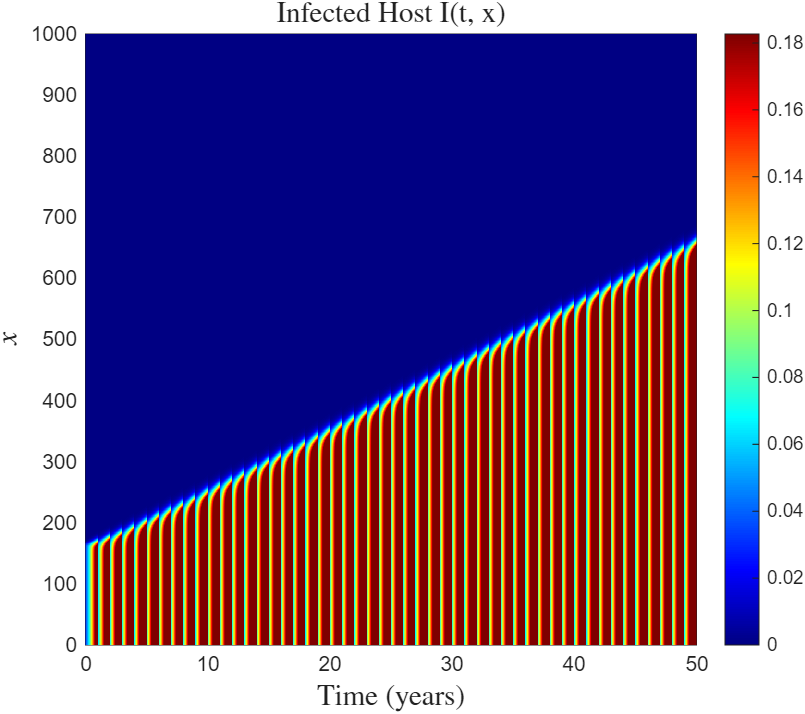}
    \end{minipage}
    \hfill
    \begin{minipage}{0.48\textwidth}
        \centering
        \includegraphics[width=\linewidth]{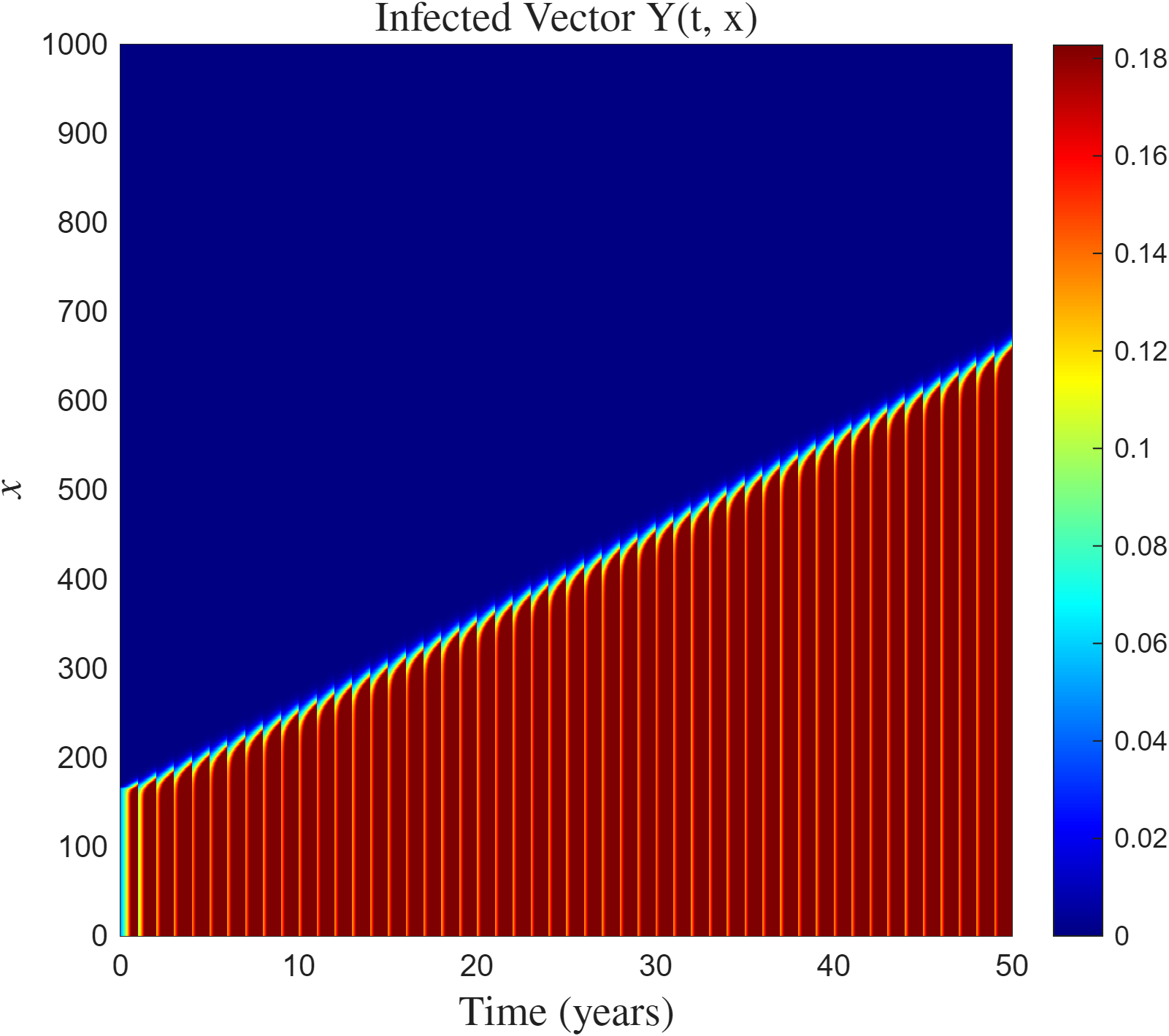}
    \end{minipage}
    \caption{Long-term spatio-temporal evolution of infected hosts $I(t, x)$ (left panel) and infected vectors $Y(t, x)$ (right panel) over $50$ years on the $(t,x)$-plane.
    The diagonal interface separating the blue disease-free region from the coloured infected region indicates that the propagation front advances at a constant speed $c^*$.
}    \label{fig:Seasonal_Time_Spatial_Evolution_Host_Vector_A}
\end{figure}

Moreover, Figure~\ref{fig:Seasonal_Time_Spatial_Evolution_Host_Vector_A} illustrates the seasonal long-term spatio-temporal evolution of infected hosts $I(t, x)$ and infected vectors $Y(t, x)$ over $50$ years as functions of space $x$ and time $t$.
The diagonal boundary between the blue region (disease-free) and the coloured region confirms the linear growth of the propagation front with a well-defined speed $c^*$. From the Figure, one may also notice the spread over each season with a partial retreat at the start of the next season, because of the jump condition.

\begin{figure}
    \centering        
    \includegraphics[width=0.5\textwidth]{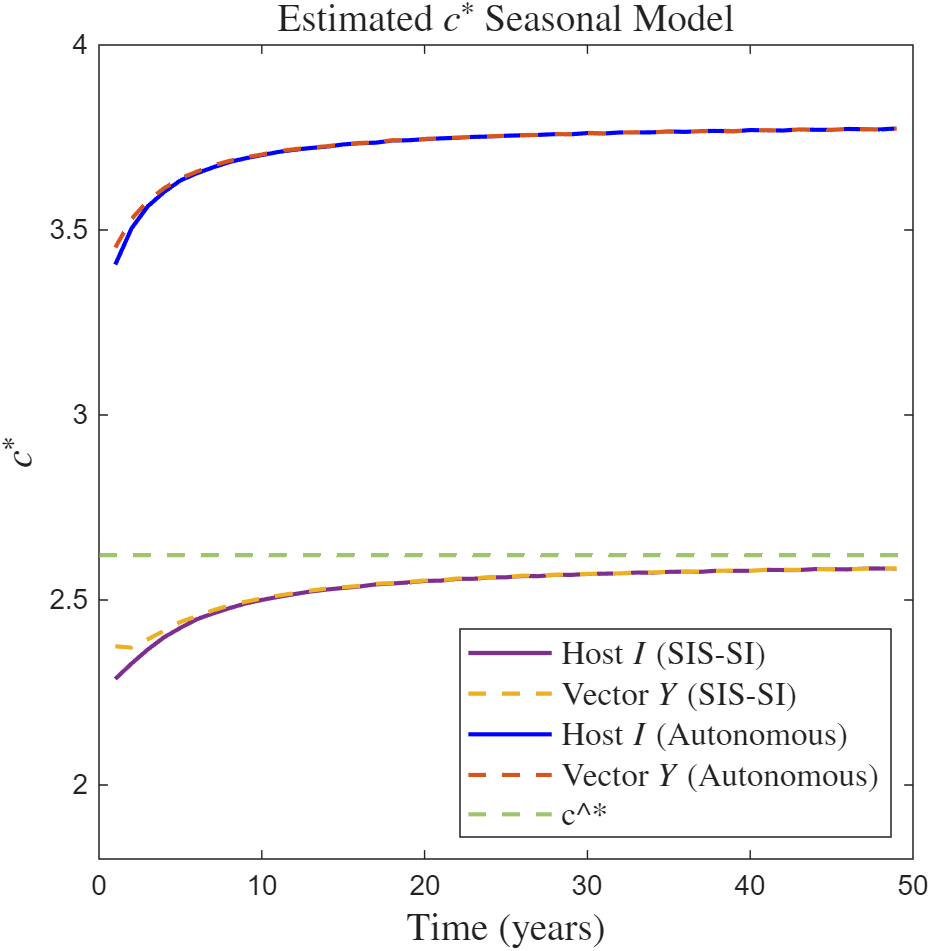}
    \caption{Propagation speed $c_{\text{num}}(n)$ defined in~\eqref{eq:c_num}, for infected hosts $I$ (solid purple line) and infected vectors $Y$ (dashed yellow line) in system~\eqref{eq:u_n_Spatial}, expressed per unit of time of the active season.
    The green dashed line marks the theoretical value $c^* \approx 2.6213$~km\,month$^{-1}$ ($10.49$~km per season) given by~\eqref{eq:approx_c_star}.
    For comparison, the solid blue and dashed red lines show the corresponding speeds for the autonomous model without seasonality.}
    \label{fig:Speed_Season_A}
\end{figure}

Finally, we compare the observed wave propagation speed with the theoretical spreading speed $c^*$, numerically computed from formula~\eqref{eq:approx_c_star}.
Specifically, we calculated $c^*$ by minimising equation~\eqref{eq:approx_c_star} over the interval $\mu \in [10^{-3}, 2]$ using MATLAB's \texttt{fminbnd} solver (with a tolerance of $10^{-8}$).
Then, evaluating $c(\mu)= \ln(\lambda(\mu))/(\mu T)$, where $\lambda(\mu)$ is computed using the explicit approximation (discussed in Appendix C) for $B_\mu\approx P e^{(A + \mu^2 D)T}$, across $100$ uniformly spaced grid points confirmed the existence of a unique interior minimum.
Numerically, we track the position of the front at the end of each season $n$ as
\begin{equation*}
    x_n = \max\{x \in [0,L] \colon I_n(T,x) \geq x_{\mathrm{th}}\},
\end{equation*}
and analogously for $Y_n$, where $x_{\mathrm{th}} = 0.01$ is a fixed threshold, and estimate the speed per unit of time as
\begin{equation} \label{eq:c_num}
    c_{\text{num}}(n) = \frac{x_n-x_{n-1}}{T},
\end{equation}
where dividing by $T$ converts the seasonal advance into speed per unit of time.
Figure~\ref{fig:Speed_Season_A} shows the propagation speed $c_{\text{num}}(n)$ at each season $n$, for both the infected hosts $I$ (solid purple line) and the infected vectors $Y$ (dashed yellow line), together with the theoretical value $c^*$ (green dashed line).
Since~$c^*$ is an asymptotic quantity, the front needs time to settle into the characteristic wave profile before propagating at the predicted speed.
After this transient, both curves converge towards $c^* \approx 2.6213$~km month$^{-1}$ ($10.49$~km per season), providing strong numerical evidence that the numerically computed propagation speed converges to the theoretical  value as $n \to \infty$, in agreement with Theorem~\ref{teo:speed_c_star}.

\subsection{SIR--SI model} \label{section:SIR--SI_Model}
Although the SIS--SI model offers a simpler starting point, it does not account for several features of vector-borne disease dynamics; in particular, we consider here acquired immunity in hosts, an important feature of WNV, as well as of many other vector-borne viral infections.
We therefore extend our framework to an SIR--SI reaction--diffusion model with seasonal impulses.
However, the inclusion of a recovered host compartment $R$ destroys the order-preserving structure of the system.
As a consequence, the model does not fit into the framework of Lui's theory for monotone dynamical systems and the results on spreading speeds established in the previous sections cannot be directly applied.
Extending the theory to this non-monotone setting is beyond the scope of the present work; we therefore investigate the SIR--SI model numerically.

During each active season $t \in [0, T]$, the spatio-temporal dynamics for season $n$ are governed by
\begin{equation} \label{eq:system_spatial_SIR_SI}
    \begin{cases}
        \dfrac{\partial S_n}{\partial t} = D_1 \dfrac{\partial^2 S_n}{\partial x^2} - \beta_1 S_n Y_n + \mu_1(1 - S_n), \\[3mm]
        \dfrac{\partial I_n}{\partial t} = D_1 \dfrac{\partial^2 I_n}{\partial x^2} + \beta_1 S_n Y_n - \gamma_1 I_n, \\[3mm]
        \dfrac{\partial Y_n}{\partial t} = D_2 \dfrac{\partial^2 Y_n}{\partial x^2} + \beta_2 (1 - Y_n) I_n - \gamma_2 Y_n,
    \end{cases}
\end{equation}
subject to the seasonal jump conditions
\begin{equation*} 
    \begin{cases}
        S_1(0, x) = 1 - I_0(x), \\
        S_n(0, x) = q S_{n-1}(T,x) + 1 - q, & \quad \text{if } n > 1, \\[2mm]
        I_1(0, x) = I_0(x), \\
        I_n(0, x) = p_1 I_{n-1}(T, x), & \quad \text{if } n > 1, \\[2mm]
        Y_1(0, x) = Y_0(x), \\
        Y_n(0, x) = p_2 Y_{n-1}(T, x), & \quad \text{if } n > 1.
    \end{cases}
\end{equation*}
In this formulation, the diffusion coefficients $D_1$ and $D_2$, transmission rates $\beta_1$ and $\beta_2$, and vector mortality rate $\gamma_2$ remain identical to those in the SIS--SI model.
The key differences in the host dynamics are as follows
\begin{itemize}
    \item $\mu_1>0$: host birth and natural mortality rate, with all newborns assumed to be susceptible;
    \item $\gamma_1 = \omega_1 + \mu_1$: total removal rate of infected hosts, where $\omega_1 > 0$ is the recovery rate.
    To maintain consistency with the SIS--SI simulations, we fix $\gamma_1$ to the same baseline value while splitting it into recovery and mortality components;
    \item $q \in [0, 1]$: 
    overwinter survival probability, with deaths compensated by $1 - q$ new births, assumed to occur instantaneously at season start; 
    \item $p_1,\, p_2 \in (0, 1)$: probabilities of remaining infected through winter for infected hosts and vectors, respectively.
\end{itemize}
In the following, we use the parameter values reported in Table~\ref{tab:param} and set $\mu_1=0.3$ and $q=0.3$. We consider the initial infection to be localised in the left part of the domain.

\begin{figure}
    \centering        
    \includegraphics[width=0.8\textwidth]{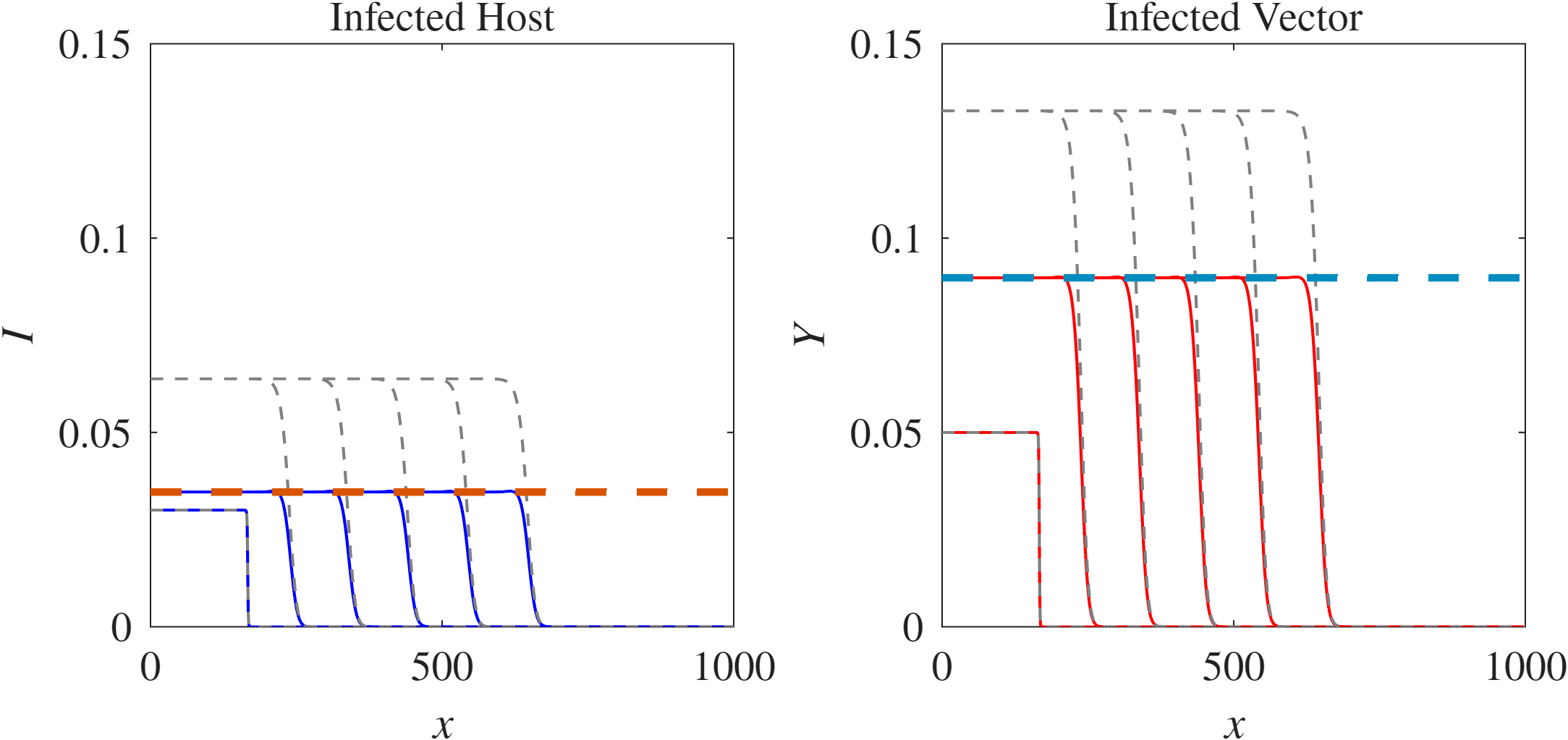}
    \caption{Spatial profiles of infected hosts $I$ (left panel, blue curves) and infected vectors $Y$ (right panel, red curves) over the spatial domain $x \in [0, 1000]$ at the beginning of each season $t = 0$.
    The grey dashed lines represent the periodic solutions for the SIS--SI system for both populations shown in Figure~\ref{fig:Seasonal_Spatial_Evolution_T_fig_A}.}
    \label{fig:Seasonal_Spatial_Evolution_T_fig_A_SIR}
\end{figure}

Figure~\ref{fig:Seasonal_Spatial_Evolution_T_fig_A_SIR} shows the spatial profiles of infected hosts $I$ (blue curves) and infected vectors $Y$ (red curves) at the beginning of each season (at time $t = 0$) for $n \geq 1$, for the SIR--SI system~\eqref{eq:system_spatial_SIR_SI}.
The grey dashed lines represent the corresponding profiles of the SIS--SI model for comparison.
Due to the structure of the SIR--SI model, the two models appear to propagate at the same asymptotic speed. Indeed, linearising at the disease-free state $(S,I,Y) = (1,0,0)$, the equations for $(I,Y)$ in the SIR--SI model coincide with the linearisation of the SIS--SI model, as do the jump conditions; hence the two models share the same linearised operator. 
This suggests that the principle of linear determinacy for spread \citep{weinberger_analysis_2002} holds also in this case, although the SIR-SI model is not monotone.

However, the endemic level reached behind the front is lower in the SIR--SI model than in the SIS--SI model: the profiles connect the disease-free equilibrium $E_0$ to a seasonal fixed point $E_F^{\text{SIR}}$ which lies below the fixed point $E_F$  of the SIS--SI model.
This is consistent with the presence of a recovered class $R$: a fraction of the host population acquires immunity and is no longer susceptible, reducing the overall infection level at the endemic state.

\begin{figure}
    \centering
    \begin{minipage}{0.48\textwidth}
        \centering
        \includegraphics[width=\linewidth]{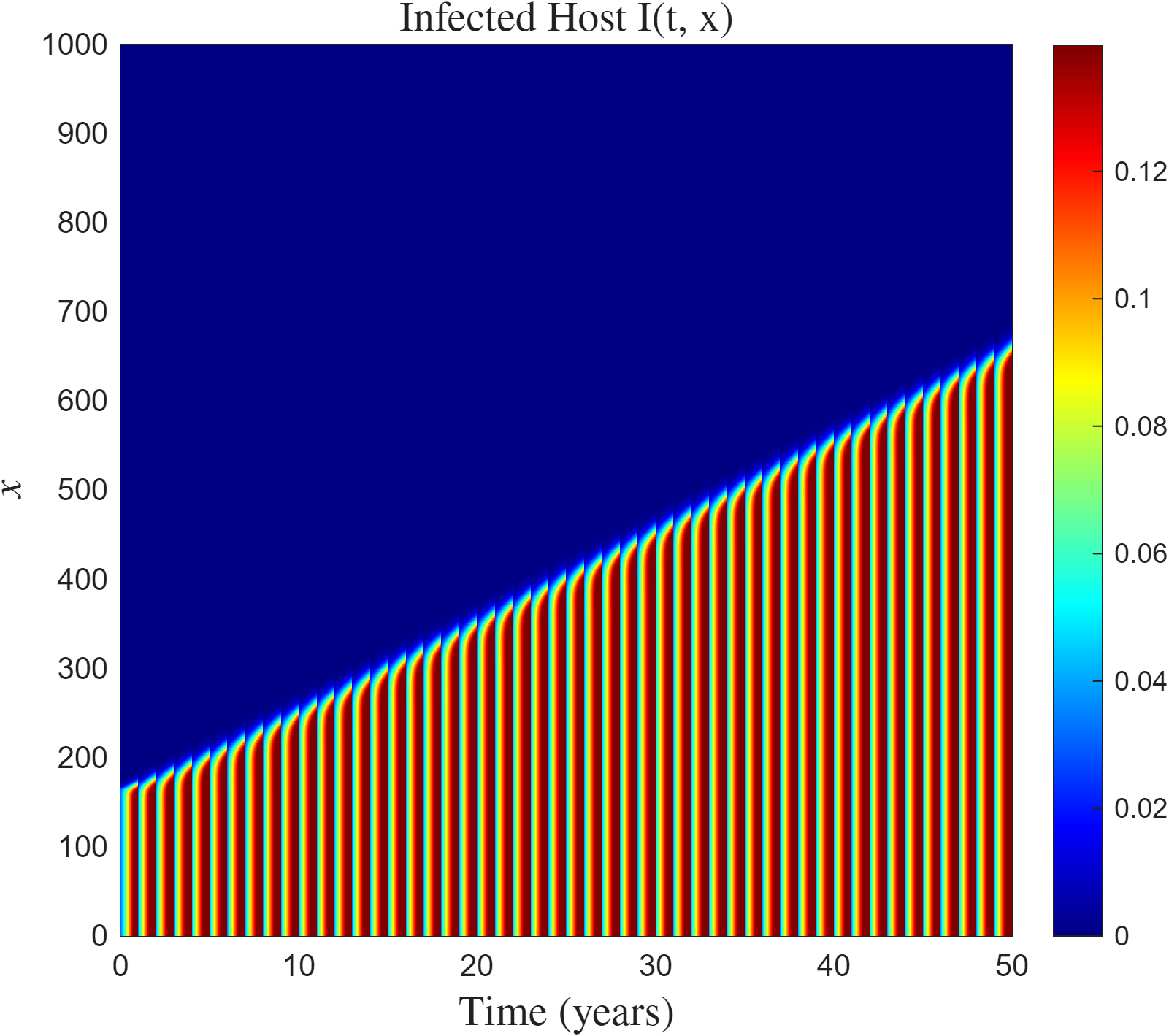}
    \end{minipage}
    \hfill
    \begin{minipage}{0.48\textwidth}
        \centering
        \includegraphics[width=\linewidth]{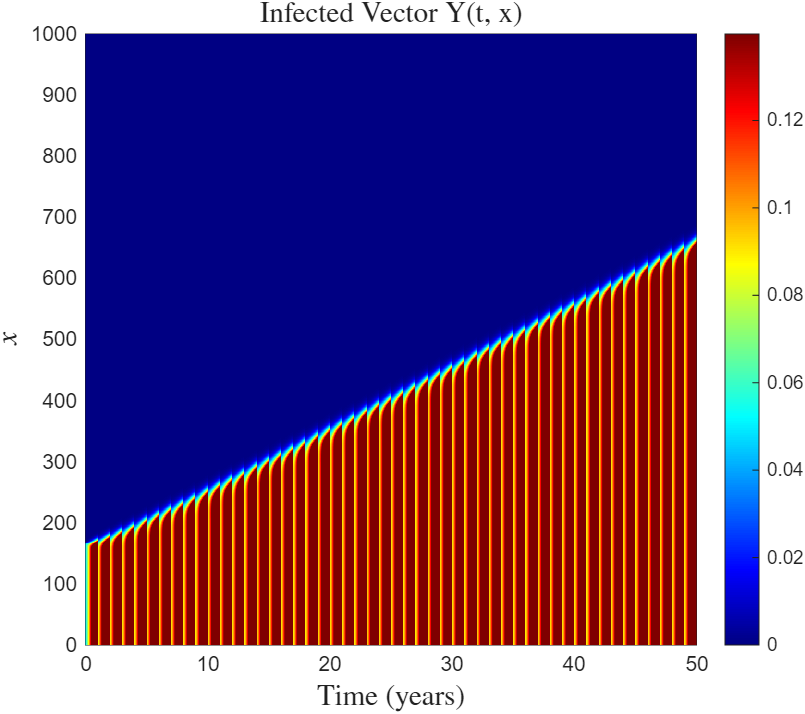}
    \end{minipage}
    \caption{Long-term spatio-temporal evolution of infected hosts $I(t, x)$ (left panel) and infected vectors $Y(t, x)$ (right panel) over $50$ years on the $(t,x)$-plane.
    The diagonal interface separating the blue disease-free region from the coloured infected region indicates that the propagation front advances at a constant speed $c^*$.}    
    \label{fig:Seasonal_Time_Spatial_Evolution_Host_Vector_A_SIR}
\end{figure}

Moreover, Figure~\ref{fig:Seasonal_Time_Spatial_Evolution_Host_Vector_A_SIR} illustrates the seasonal long-term spatio-temporal evolution of $I$ and $Y$ over $50$ years as functions of space $x$ and time $t$.
The diagonal boundary between the blue region (disease-free) and the coloured region confirms the linear growth of the propagation front with an approximately constant speed $c^*$.

\section{Conclusion}
In this work, we have studied the spatial spread of a vector-borne disease in a seasonal environment, modelled by a reaction--diffusion system~\eqref{eq:Spatial_n} with impulsive inter-seasonal conditions~\eqref{eq:IC_Spatial_n}.
The SIS--SI model studied here is the simplest model for a vector-borne infection. In this framework, the theory of~\citet{lui_biological_1989} applies, due to its cooperative and monotone structure.
The seasonal behaviour is governed by a discrete-time recursion represented by a nonlinear operator $Q$ defined in~\eqref{eq:Q_rec_u_n}, which maps the state of the system at the beginning of each transmission season to the state at the beginning of the following one.

First, under the threshold condition $\rho(F'(0,0)) > 1$, we proved the existence and uniqueness of a positive, non-trivial and globally attractive fixed point $E_F \in \Omega^*$ for the discrete map $F$ defined in~\eqref{Def:map_F}, associated with the non-spatial model (Theorem~\ref{teo:F_fixed_point}).
The seasonal periodic solution of the non-spatial model starts from $E_F$ at the beginning of a season, evolves according to~\eqref{eq:ODE_n} during the active season and, after the winter impulse, returns to $E_F$ at the beginning of the next one.
This fixed point represents the endemic state to which the non-spatial system converges at the beginning of each season and plays the role of the positive equilibrium in the spatial propagation theory.

Subsequently, we established the existence of an asymptotic speed of propagation $c^*$ for the seasonal spatial model~\eqref{eq:Spatial_n} (Theorem~\ref{teo:speed_c_star}).
For initial conditions with compact support, the epidemic front propagates at speed $c^*$: ahead of the front, the system converges to the disease-free equilibrium $E_0$, while behind the front, both populations converge to the seasonal endemic fixed point $E_F$.
Following the work of~\citet{lui_biological_1989}, we derived an explicit characterisation for the asymptotic propagation speed $c^*$ given by~\eqref{eq:approx_c_star}, which depends on all the parameters of the model.

The numerical simulations presented in Section~\ref{section: Numerical Simulation} confirm our theoretical predictions.
Specifically, the numerically estimated propagation speed converges to the theoretical value $c^*$ as the number of seasons increases. Moreover, the comparison with the autonomous model shows that seasonality substantially slows down the invasion and lowers the level of infection behind the front.

A natural extension is the SIR--SI model; however, the system is no longer monotone, and the theoretical analysis becomes significantly more involved.
On the other hand, the numerical simulations suggest that the qualitative behaviour and the asymptotic velocity are preserved, providing strong evidence that the analytical results could be extended to more realistic models and non-monotone epidemiological systems. 
Since the SIS--SI and SIR--SI models share the same linearisation at the disease-free state, they are expected to share the same spreading speed.
A rigorous proof of the existence of an asymptotic spreading speed for the seasonal SIR--SI model remains an open problem.

Several directions remain open for future work.
Specifically, these methods could be applied to more general inter-seasonal conditions for $I_n(0,x)$ and $Y_n(0,x)$.
For instance, the initial states could depend non-linearly (but still monotonically increasing) on $I_{n-1}(T, x)$ and $Y_{n-1}(T, x)$, or also on time-integrated terms of the form $\int_0^T g(t) Y_{n-1}(t,x) \,\mathrm{d}t$ with $g(t) \geq 0$, representing egg deposition or overwintering stages.

Additionally, inter-seasonal movement could be incorporated via a spatial convolution $p_1 \int_\mathbb{R} k(x-y) I_{n-1}(T, y) \,\mathrm{d}y$, where the kernel $k(\cdot)$ models vector or host dispersion during the non-transmission season.

One could also relax the assumption of constant populations, allowing for infection-related deaths, although the model behaviour may become much more complex even in the framework of ordinary differential equations \citep{Garba_Backward_2008}.

Another important direction is the extension of the model to a two-dimensional spatial domain $x \in \mathbb{R}^2$ and the inclusion of spatially heterogeneous parameters.
This would enhance the model's realism by reflecting the variability of landscape, climate, and vector abundance across a geographic region. 
In this respect, we plan to develop a more detailed model for the West Nile virus and to compare its simulations with the observed invasion speeds and the results from a simplified model like the one presented here.

In conclusion, we believe that the models presented here, in which seasonality is explicitly taken into account through impulsive inter-seasonal conditions, provide a framework for the analysis of vector-borne diseases in temperate climates that is more realistic both of models with constant parameter values and also of models with periodic coefficients that however do not include a winter season with no infection transmission. 
In this framework, we proved that the infection still spreads at a well-defined speed $c^*$; the comparison with the corresponding autonomous model shows that the season without transmission significantly slows down the invasion.

\section*{Acknowledgements}
The authors thank Simone De Reggi for help in the numerical computation of the matrix $B_\mu$ (Appendix~\ref{App:Proof of teo c_star_approx}), and Francesco Serra Cassano for help in the proof of Lemma~\ref{Lemma:fourier_decay}. The authors are members of the \emph{Unione Matematica Italiana} (UMI) group ``\emph{Modellistica Socio-Epidemiologica}'' (UMI-MSE) and of the following groups of the \emph{Istituto Nazionale di Alta Matematica} (INdAM): GNAMPA  (AP), and GNFM (MS, CS). The PhD scholarship of MS was supported through EIC Horizon Prize on Early Warning for Epidemics to EYWA.

\begin{appendix}

\section{Proof of Proposition~\ref{prop:cond_rho}} \label{App:Proof of Theorem prop:cond_rho}
In this section, we provide the detailed algebraic derivation of the condition for the spectral radius, that is, $\rho(F'(0,0))>1$, presented in Proposition~\ref{prop:cond_rho}.
\begin{proof}
    In order to prove that $\rho(F'(0, 0))>1$, it is more convenient to consider the complementary inequality, $\rho(F'(0, 0)) \leq 1$ and determine the conditions under which it fails.
    We first establish the condition for $\rho(F'(0, 0)) < 1$, following the approach used in~\citet{sabbatino_theoretical_2025}.
    The linearisation of the seasonal map at the disease-free equilibrium is $u_{n+1}=F'(0,0) u_n$, where $F'(0,0)=Pe^{AT}$, $A$ is defined in~\eqref{Def:matrix_A} and $P=\operatorname{diag}(p_1, p_2)$.
    Therefore, the local stability of the disease-free equilibrium is determined by the spectral radius of $F'(0,0)$.
    Let $\lambda_1$ and $\lambda_2$ be the real eigenvalues of the matrix $A$, which are explicitly given by 
    \begin{equation*}
        \lambda_{1,2} = \dfrac{-(\gamma_1 + \gamma_2) \pm \sqrt{\Delta}}{2}, 
    \end{equation*}
    with $\lambda_1>\lambda_2$ and $\Delta = 4 \beta_1 \beta_2 + (\gamma_2 - \gamma_1)^2>0$.
    Using the decomposition $A = U \Lambda U^{-1}$, where $U$ is a matrix of eigenvectors of $A$ and $\Lambda=\text{diag}(\lambda_1, \lambda_2)$ is a diagonal matrix with the eigenvalues of $A$, we can express the matrix $F'(0, 0)$ as 
    \begin{equation*}
        F'(0, 0)= P e^{AT}
        = 
       P U e^{\Lambda T} U^{-1} = 
       P U
        \begin{pmatrix}
            e^{\lambda_1 T} & 0 \\[1mm]
            0 & e^{\lambda_2 T}
        \end{pmatrix}
        U^{-1} .
    \end{equation*}
    From the properties of the determinant, it follows that
    \begin{equation*}
        \det(F'(0, 0)) = \det(P) e^{(\lambda_1 + \lambda_2)T} = p_1 p_2 e^{-(\gamma_1 + \gamma_2) T}.
    \end{equation*}
    The next step is to compute the trace of the matrix  $F'(0, 0)$, where, after some computations, the diagonal entries of $F'(0, 0)$ are
    \begin{align*} 
        [F'(0, 0)]_{11} &= p_1 \left( \dfrac{(\gamma_2 - \gamma_1) (e^{\lambda_1 T} - e^{\lambda_2 T})}{2 \sqrt{\Delta}} + \dfrac{e^{\lambda_1 T} + e^{\lambda_2 T}}{2} \right) > 0,
        \\[3mm] 
        [F'(0, 0)]_{22} &= p_2 \left( \dfrac{(\gamma_1 - \gamma_2 ) (e^{\lambda_1 T} - e^{\lambda_2 T})}{2 \sqrt{\Delta}} + \dfrac{e^{\lambda_1 T} + e^{\lambda_2 T}}{2} \right) > 0.
    \end{align*}
    Both terms are positive since $|\gamma_1-\gamma_2| < \sqrt{\Delta}$.
    
    Therefore, the trace of $F'(0, 0)$ is
    \begin{equation*}
        \text{tr}(F'(0, 0))= (p_1-p_2)\dfrac{(\gamma_2-\gamma_1)(e^{\lambda_1 T} - e^{\lambda_2 T})}{2 \sqrt{\Delta}} + (p_1+p_2)\dfrac{e^{\lambda_1 T} + e^{\lambda_2 T}}{2},
    \end{equation*}
    which is strictly positive.
    
    Our goal is to identify the condition ensuring that $\rho (F'(0, 0)) < 1$.
    However, its explicit expression is algebraically complex and not easy to interpret.
    Instead, it is preferable to use the well-known Jury conditions.
    \begin{mypropJC}
        For a $2\times 2$ matrix $G$, we have
        \begin{equation} \label{eq:Juri_condition}
            \rho (G) < 1 \iff 
            \left\{\setlength\arraycolsep{0.1em}
            \begin{array}{rll}
                \det(G) &<& 1, \\[3mm]
                \text{tr}(G) &< &\det(G)+ 1, \\[3mm]
                \text{tr}(G) &> &-\det(G) -1.
            \end{array} \right.
        \end{equation}
    \end{mypropJC} 
    Now, we check the Jury conditions in~\eqref{eq:Juri_condition}.
    The first condition $p_1 p_2 e^{-(\gamma_1 + \gamma_2) T} <1$, is always satisfied since $p_1, p_2 \in (0, 1)$ and the exponential term is less than or equal to $1$.
    Furthermore, since both the trace and the determinant of $F'(0, 0)$ are positive, the third condition 
    \begin{equation*}
        \text{tr}(F'(0, 0)) + \det(F'(0, 0)) + 1>0,   
    \end{equation*}
    is always verified.
    We still have to prove the second condition of~\eqref{eq:Juri_condition}, which is
    \begin{align*}
        &\text{tr}(F'(0, 0)) < \det(F'(0, 0)) +1 \\[3mm]
        &\iff  (p_1-p_2)\dfrac{(\gamma_2-\gamma_1)(e^{\lambda_1 T} - e^{\lambda_2 T})}{2 \sqrt{\Delta}} + (p_1+p_2)\dfrac{e^{\lambda_1 T} + e^{\lambda_2 T}}{2} < p_1 p_2 e^{-(\gamma_1 + \gamma_2) T} + 1 \\[3mm]
        &\iff (p_1-p_2)(\gamma_2-\gamma_1)(e^{\lambda_1 T} - e^{\lambda_2 T}) + \sqrt{\Delta}(p_1+p_2)(e^{\lambda_1 T} + e^{\lambda_2 T})\\[3mm]
        &\hspace{2.5cm} < 2 \sqrt{\Delta} p_1 p_2 e^{-(\gamma_1 + \gamma_2) T} + 2 \sqrt{\Delta} .
    \end{align*}
    We obtain that $\rho(F'(0, 0)) <1$ if and only if 
    \begin{equation*}
        \begin{aligned}
            (p_1-p_2)(\gamma_2-\gamma_1)&(e^{\lambda_1 T} - e^{\lambda_2 T}) + \sqrt{\Delta}(p_1+p_2)(e^{\lambda_1 T} + e^{\lambda_2 T}) \\[3mm]
            &< 2 \sqrt{\Delta} p_1 p_2 e^{-(\gamma_1 + \gamma_2) T} + 2 \sqrt{\Delta} .
        \end{aligned}
    \end{equation*}
    At this stage, we determine the parameter combinations for which the spectral radius satisfies $\rho(F'(0, 0)) = 1$.
    This condition is equivalent to verifying that
    \begin{equation*}
        \det(F'(0, 0))-\text{tr}(F'(0, 0)) = -1,
    \end{equation*}
    which is the following condition
    \begin{equation*}
        \begin{aligned}
            (p_1-p_2)(\gamma_2-\gamma_1)&(e^{\lambda_1 T} - e^{\lambda_2 T}) + \sqrt{\Delta}(p_1+p_2)(e^{\lambda_1 T} + e^{\lambda_2 T}) \\[3mm]
            &= 2 \sqrt{\Delta} p_1 p_2 e^{-(\gamma_1 + \gamma_2) T} + 2 \sqrt{\Delta} .
        \end{aligned}
    \end{equation*}
    Consequently, $\rho(F'(0, 0))>1$, is satisfied if and only if 
    \begin{equation*}
        \begin{aligned}
            (p_1-p_2)(\gamma_2-\gamma_1)&(e^{\lambda_1 T} - e^{\lambda_2 T}) + \sqrt{\Delta}(p_1+p_2)(e^{\lambda_1 T} + e^{\lambda_2 T}) \\[3mm]
            &> 2 \sqrt{\Delta} p_1 p_2 e^{-(\gamma_1 + \gamma_2) T} + 2 \sqrt{\Delta} .
        \end{aligned}
    \end{equation*}
    This completes the proof of Proposition~\ref{prop:cond_rho}.
\end{proof}

\section{Proof of Lemma~\ref{Lemma:Q_properties3}} \label{App:Proof of Lemma Q_properties3}
In this section, we provide the detailed proof of Lemma~\ref{Lemma:Q_properties3}.
\begin{proof}
    Let $\{v_j\}_{j \geq 0} \subset \mathcal{C}_{E_F}$.
    Since $Q$ is order-preserving (Lemma~\ref{Lemma:Q_properties}b) and $E_F$ is a fixed point of $Q$, the family $\{Q[v_j]\}_{j  \geq 0}$ is uniformly bounded on $\mathbb{R}$, indeed
    \begin{equation*}
        E_0=Q[E_0] \leq Q[v_j](x) \leq Q[E_F] = E_F, \qquad \forall  x \in \mathbb{R}, \, j \geq 0.
    \end{equation*}
    To establish equicontinuity, we recall that $Q$ is defined as the composition $P \, \cdot \, R_T$ in formula~\eqref{eq:Q_P_R}, where $R_T$ is the evolution operator of the reaction--diffusion system~\eqref{eq:u_n_Spatial} at time $t=T$.
    By standard parabolic regularity~\citet[Section~14.A]{smoller_shock_2012}, there exists a constant $C_T > 0$ depending only on $T$ and the coefficients of the system~\eqref{eq:u_n_Spatial}, such that
    \begin{equation*}
        \left\|\frac{\partial}{\partial x} R_T[v_j]\right\|_\infty 
        \leq C_T \|v_j\|_\infty \leq C_T K =: M, \quad j \geq 0,
    \end{equation*}
    where $K$ is a uniform bound for $\|v_j\|_\infty$.
    By the mean value theorem, the sequence $\{Q[v_j]\}_{j \geq 0}$ is uniformly Lipschitz with constant $L = \max\{p_1, p_2\} M$ 
    \begin{equation*}
        \begin{aligned}
            \Big |Q[v_j](x)-Q[v_j](y) \Big| 
            & \leq \Big |P \, \cdot \, \left( R_T[v_j](x)-R_T[v_j](y) \right) \Big | \\
            & \leq \max \{ p_1, p_2\} M |x-y| \\
            & = L |x-y|, &\quad x, y \in \mathbb{R}, j \geq 0.
        \end{aligned}
    \end{equation*}
    Hence $\{Q[v_j]\}_{j \geq 0}$ is uniformly bounded and equicontinuous on $\mathbb{R}$.
    By the Ascoli--Arzelà theorem, every subsequence admits a further subsequence converging uniformly on every bounded subset of $\mathbb{R}$.
\end{proof}

\section{Proof of Theorem~\ref{teo:c_star_approx}} \label{App:Proof of teo c_star_approx}
The proof of Theorem~\ref{teo:c_star_approx} consists in showing that the map $Q$ satisfies the hypotheses of Theorem~\ref{teo:Theorem_Lui_speed_approx}.

In the proof we will need the following Lemma.
\begin{lemma} \label{Lemma:fourier_decay}
    Let $h \colon \mathbb{R} \to \mathcal{M}_m(\mathbb{C})$ be defined by $h(x) = e^{A - x^2 D}$, where the matrix $A \in \mathcal{M}_m(\mathbb{C})$ and $D = \operatorname{diag}(d_1, \ldots, d_m)$ with $d_i > 0$ for $i = 1, \ldots, m$. 
    Then the Fourier transform $\mathcal{F}[h](y) = \int_{\mathbb{R}} e^{-ixy}\, h(x) \,\mathrm{d}x$ satisfies
    \begin{equation*}
        \|\mathcal{F}[h](y)\| \leq C \cdot e^{-\kappa y^2}, \quad y \in \mathbb{R},
    \end{equation*}
    where $C = \exp\left(\lambda_{\max}\left((A+A^*)/2\right)\right) \cdot \int_{\mathbb{R}} \exp{(-D_m x^2)} \,\mathrm{d}x < +\infty$, $\kappa = 1/(4D_M)$, $D_M := \max_{i} d_i$ and $D_m := \min_{i} d_i > 0$.

    In particular, applying the result with $A$ and $D$ replaced by $AT$ and $DT$, the function $g(x) = e^{(A - x^2 D)T}$ satisfies
    \begin{equation*}
        \|\mathcal{F}[g](y)\| \leq C_T \cdot e^{- \kappa_T y^2}, \quad y \in \mathbb{R}, 
    \end{equation*}
    where $C_T = \exp\left(T \,\lambda_{\max}\left((A+A^*)/2\right)\right) \cdot \int_{\mathbb{R}} \exp{(-D_m T x^2)} \,\mathrm{d}x < +\infty$ and $\kappa_T = 1/(4D_M T)$.
\end{lemma}
This lemma may be present in the literature, but since we did not find it, we provide a proof at the end of this Section. 

\begin{proof}[Proof of Theorem~\ref{teo:c_star_approx}]
    We begin by proving inequality~\eqref{eq:Q_upper_bound}.
    Consider the reaction--diffusion system~\eqref{eq:Spatial_n}, written as $u_t = D u_{xx} + f(u)$, with initial condition $u(0,\cdot) = u_0 = (I_0, Y_0)$, where $u = (I,Y)$, $f$ is defined in~\eqref{Def:f_function} and $D = \operatorname{diag}(D_1, D_2)$ is the positive diagonal matrix of diffusion coefficients.
    Let $\bar{u} = (\bar{I}, \bar{Y})$ be the solution of the linearisation of~\eqref{eq:Spatial_n} at $E_0$,
    \begin{equation} \label{eq:system_spatial_Lin}
        \begin{cases}
            \dfrac{\partial \bar{I}}{\partial t} = D_1 \dfrac{\partial^2 \bar{I}}{\partial x^2} + \beta_1 \bar{Y} - \gamma_1 \bar{I},\\[3mm]
            \dfrac{\partial \bar{Y}}{\partial t} = D_2 \dfrac{\partial^2 \bar{Y}}{\partial x^2} + \beta_2 \bar{I} - \gamma_2 \bar{Y},
        \end{cases}
        \qquad t \in [0,T],\ x \in \mathbb{R},
    \end{equation}
    with the same initial condition $\bar{u}(0,\cdot) = u_0$.

    Since $(I,Y) \in \Omega$, we have $(1-I)Y \leq Y$ and $(1-Y)I \leq I$, so that every solution $u$ of~\eqref{eq:Spatial_n} is a sub-solution of the linear system~\eqref{eq:system_spatial_Lin}
    \begin{equation*}
        \begin{cases}
            \dfrac{\partial I}{\partial t} \leq D_1 \dfrac{\partial^2 I}{\partial x^2} + \beta_1 Y - \gamma_1 I ,\\[3mm]
            \dfrac{\partial Y}{\partial t} \leq D_2 \dfrac{\partial^2 Y}{\partial x^2} + \beta_2 I - \gamma_2 Y.
        \end{cases}
    \end{equation*}
    Introducing the linear operator
    \begin{equation*}
        \mathcal{L} :=
        \begin{pmatrix}
            D_1 \partial_{xx}-\gamma_1 & \beta_1\\[1mm]
            \beta_2 & D_2 \partial_{xx}-\gamma_2
        \end{pmatrix},
    \end{equation*}
    the comparison principle yields
    \begin{equation*}
        u(t, x)\leq \bar{u}(t, x) = (e^{\mathcal{L}t} u_0)(x), \qquad  t \in [0, T], \, x \in \mathbb{R}.
    \end{equation*}
    Evaluating at $t = T$ and multiplying by the survival probability matrix $P$, which preserves the order, we obtain 
    \begin{equation*}
        Q[u_0](x) \leq P (e^{\mathcal{L}T} u_0) (x), \qquad x \in \mathbb{R}.
    \end{equation*}
    
    Let $\mathcal{F}[g](\omega) = \int_{\mathbb{R}} g(x)\, e^{-i\omega x}\,\mathrm{d}x$ denote the Fourier transform.
    Applying $\mathcal{F}$ to~\eqref{eq:system_spatial_Lin}, we obtain the linear ODE system
    \begin{equation*}
        \partial_t \mathcal{F}[\bar{u}](t,\omega) = M(\omega)\, \mathcal{F}[\bar{u}](t,\omega), \qquad \omega \in \mathbb{R},
    \end{equation*}
    where
    \begin{equation*}
        M(\omega) = A - \omega^2 D =
        \begin{pmatrix}
            -D_1 \omega^2 - \gamma_1 & \beta_1 \\[1mm]
            \beta_2 & -D_2 \omega^2 - \gamma_2
        \end{pmatrix},
    \end{equation*}
    and $A$ is defined in~\eqref{Def:matrix_A}; hence $\mathcal{F}[\bar{u}](t,\omega) = e^{M(\omega)t}\, \mathcal{F}[u_0](\omega)$.
    Applying the inverse Fourier transform and Fubini's theorem yields
    \begin{equation*}
        \begin{aligned}
            \bar{u}(t,x) &= \dfrac{1}{2 \pi} \int_{\mathbb{R}} \mathcal{F}[\bar{u}](t, \omega) e^{i \omega x} \,\mathrm{d}\omega \\
            &= \dfrac{1}{2 \pi} \int_{\mathbb{R}} e^{M(\omega)t} \left( \int_{\mathbb{R}} u_0(y) e^{-i \omega y} \,\mathrm{d}y \right) e^{i \omega x} \,\mathrm{d}\omega \\
            &= \int_{\mathbb{R}} \left( \frac{1}{2\pi} \int_{\mathbb{R}} e^{M(\omega)t} e^{i \omega (x-y)} \,\mathrm{d}\omega \right) u_0(y) \,\mathrm{d}y.
        \end{aligned}
    \end{equation*}
    For $t=T$, we define the spatial kernel functions $k_{sr}(z)$
    \begin{equation*}
        k_{sr}(z) := \frac{1}{2\pi} \int_{\mathbb{R}} \left[ e^{M(\omega)T} \right]_{sr} e^{i \omega z} \,\mathrm{d}\omega, \quad r,s=1,2.
    \end{equation*}
    Evaluating the component-wise linear solution at the end of the season ($t=T$), we obtain by the convolution theorem~\citep{folland_fourier_2009}
    \begin{equation} \label{eq:u_bar_equi}
        \bar u_s(T, x) = \sum_{r=1}^2 \int_{\mathbb{R}} k_{sr}(x-y) u_{0,r}(y) \,\mathrm{d}y 
        = \sum_{r=1}^2 \int_{\mathbb{R}} u_{0,r}(x-y) k_{sr}(y) \,\mathrm{d}y, \quad s=1,2.
    \end{equation}
    Finally, multiplying by the survival probability $p_s$ and applying the comparison principle $u(T,x) \leq \bar{u}(T,x)$, we obtain
    \begin{equation*}
        (Q[u_0])_s(x) \leq p_s \bar{u}_s(T, x) = \sum_{r=1}^2 \int_{\mathbb{R}} u_{0,r}(x-y) 
        p_s k_{sr}(y) \,\mathrm{d}y
        , \quad s=1,2,
    \end{equation*}
    which proves~\eqref{eq:Q_upper_bound} with $m_{sr}(\mathrm{d}y) = p_s k_{sr}(y) \,\mathrm{d}y$.

    For $\delta \geq 1$ the inequality is trivial, since its right-hand side is non-positive while $Q[u] \geq E_0$.
    Therefore, we fix $\delta \in (0, 1)$ and look for $\varepsilon \gg E_0$ such that the inequality holds for all $u_0$ with $E_0 \leq u_0 \leq \varepsilon$.
    Let $u = (I,Y)$ be the solution of the nonlinear system $u_t = D u_{xx} + f(u)$ with $u(0,\cdot) = u_0$, and recall that $\bar{u}$ denotes the solution of the linear system~\eqref{eq:system_spatial_Lin} $\bar u_t=D \bar u_{xx} + A \bar u$ with the same initial condition.
    Let $c>0$ and assume that
    \begin{equation} \label{eq:cond_c}
        \beta_2 I(t,x) \leq c,\quad \beta_1Y(t,x) \leq c, \qquad t \in [0,T],\, x \in \mathbb{R}.
    \end{equation}
    Since $I, Y \geq 0$, we have $\beta_1 I Y \leq cI$ and $\beta_2 I Y \leq c Y$, so that
    \begin{equation}\label{eq:u_super-sol}
        \begin{aligned}
            f_1(u) &= \beta_1 Y - \gamma_1 I - \beta_1 I Y \geq \beta_1 Y - \gamma_1 I - c I, \\
            f_2(u) &= \beta_2 I - \gamma_2 Y - \beta_2 I Y \geq \beta_2 I - \gamma_2 Y - c Y.
        \end{aligned}
    \end{equation}     
    Let $v(t,x)=(\tilde I, \tilde Y)(t,x)$ be the solution of  
    \begin{equation}
    \label{eq:system_scaled_linear_tilde}
        \begin{cases}
            \dfrac{\partial \tilde{I}}{\partial t} = D_1 \dfrac{\partial^2 \tilde{I}}{\partial x^2} + \beta_1 \tilde{Y} - \gamma_1 \tilde{I}-c \tilde I,\\[0.3cm]
            \dfrac{\partial \tilde{Y}}{\partial t} = D_2 \dfrac{\partial^2 \tilde{Y}}{\partial x^2} +  \beta_2 \tilde{I} - \gamma_2 \tilde{Y} -c \tilde Y,
        \end{cases}
    \end{equation}
    with initial condition $v_0 = u_0 \in \mathcal{C}_\varepsilon$.
    The system~\eqref{eq:system_scaled_linear_tilde} can be rewritten in a compact form $v_t = D v_{xx} + (A - c\,\mathrm{Id}) v$, whose the solution is $v(t,x)=e^{-ct} \bar u(t,x)$.

    From~\eqref{eq:u_super-sol}, $u$ is a super-solution of the system~\eqref{eq:system_scaled_linear_tilde}; hence, by the comparison principle, we obtain
    \begin{equation*}
        u(t,x) \geq v(t,x) = e^{-ct} \bar u(t,x), \quad t \in [0,T],\, x \in \mathbb{R}.
    \end{equation*}
    We now choose $c$ such that $e^{-ct} \geq (1-\delta)$, i.e.\ $c \leq -\log(1-\delta)/T$.
    Since $0 \leq u \leq \bar{u}$ and $\bar{u}$ depends linearly on $u_0$, it is possible to choose $\varepsilon$ sufficiently small such that condition~\eqref{eq:cond_c} holds.
    Therefore, for all $u_0$ with $E_0 \leq u_0 \leq \varepsilon$, multiplying by $p_s$ and using the convolution representation of $\bar{u}(T,\cdot)$ obtained in the first part of the proof~\eqref{eq:u_bar_equi}, we obtain
    \begin{equation*}
        Q_s[u_0](x) = p_s\, u_s(T,x) \geq (1-\delta)\, p_s\, \bar{u}_s(T,x)
        = (1-\delta) \sum_{r=1}^2 \int_{\mathbb{R}} u_{0,r}(x-y)\, m^{sr}(\mathrm{d}y), \qquad s = 1,2,
    \end{equation*}
    with the same measures $m^{sr}$ as in~\eqref{eq:Q_upper_bound}. This proves~\eqref{eq:Q_lower_bound}.

    For $\mu \in \mathbb{R}$, we compute
    \begin{align*}
        b_{sr}(\mu) &= \int_{\mathbb{R}} e^{\mu x} m_{sr}(\mathrm{d}x)\\
        &=p_s \int_{\mathbb{R}} e^{\mu x}  k_{sr}(x)  \,\mathrm{d}x\\
        & = \dfrac{p_s}{2 \pi} \int_{\mathbb{R}} e^{\mu x}\int_{\mathbb{R}}  \left[ e^{M(\omega)T} \right]_{sr} e^{i \omega x} \,\mathrm{d}\omega \,\mathrm{d}x, & \quad s,r=1,2.
    \end{align*}

    The internal integral is the Fourier transform $\mathcal{F}$ (recall that $M(\omega)=M(-\omega)$) of $\left[ e^{M(\omega)T} \right]_{sr}$ computed in $x$. Since $M(\omega)T = (A -D \omega^2)T$ for the matrix $A$ and $D$ positive diagonal, we can apply Lemma~\ref{Lemma:fourier_decay} to each component $[e^{M(\omega)T}]_{sr}$, to obtain that the norm of the internal integral decays like $C_Te^{-  \kappa_Tx^2}$ for some $\kappa_T >0$ and thus $e^{\mu x}k_{sr}(x) \in L^1(\mathbb{R})$, so that $b_{sr}(\mu)$ is well defined for all $\mu \in \mathbb{R}$ and $s,r=1,2$.        

    Therefore, we introduce the matrix
    \begin{equation*}
        B_{\mu} :=  \big[b_{sr}(\mu)\big]_{s,r=1,2}.
    \end{equation*}
    Computing the matrix at $\mu=0$, we obtain 
    \begin{multline*}
        B_{0} =  \big[b_{sr}(0)\big]_{s,r=1,2}
        =\left[  \dfrac{p_s}{2 \pi} \int_{\mathbb{R}} \left[  \int_{\mathbb{R}} e^{M(\omega)T} \right]_{sr}e^{i \omega x} \,\mathrm{d}\omega  \,\mathrm{d}x \right]_{s,r=1,2} \\= \dfrac{p_s}{2 \pi} \left\langle 1, \mathcal{F} \left (\left[ e^{M(\omega)T} \right]_{sr} \right) \right\rangle 
        = p_s \left \langle \updelta_{\text{Dirac}} (\omega), \left[ e^{M(\omega)T} \right]_{sr} \right \rangle
        =P e^{M(0)T}=P e^{AT},
    \end{multline*}
    where $\langle\cdot,\cdot\rangle$ represents the duality among temperate distributions. 
    
    The matrix $P e^{AT}$ is irreducible since $A$ is Metzler and irreducible and $p_1, p_2 \in (0, 1)$.
    By applying Theorem~\ref{teo:Theorem_Lui_speed_approx}, we can conclude that formula~\eqref{eq:approx_c_star} holds.
\end{proof}

Note that the condition $\lambda(0)>1$, which is crucial to ensure the positivity of $c^*$, is equivalent to $\rho (F'(0, 0))>1$ defined in~\eqref{eq:inequality_rho} .

In the special case where $D = d \, \mathrm{Id}$ ($d > 0$), the matrices $A$ and $D$ commute, yielding $e^{M(i\mu)T} = e^{AT-\mu^2 DT} = e^{-\mu^2 DT} e^{AT}$. 
Moreover, under this assumption, the integral defining $b_{sr}(\mu)$ can be evaluated explicitly. 
Indeed, we have
\begin{equation*}
    \begin{aligned}
        k_{sr}(x) & = \frac{1}{2\pi} \int_{\mathbb{R}} \left[ e^{M(\omega)T} \right]_{sr} e^{i \omega z} \, \mathrm{d}\omega \\[1.5mm]
        & = \left[ e^{AT} \right]_{sr} \frac{1}{2\pi} \int_{\mathbb{R}} e^{-d \omega^2 T} e^{i\omega x} \, \mathrm{d}\omega \\[1.5mm]
        & = \left[ e^{AT} \right]_{sr} \frac{1}{\sqrt{4 \pi dT}}\, e^{-\frac{x^2}{4dT}}, & \quad s,r=1,2.
    \end{aligned}
\end{equation*}
Therefore, the term $b_{sr}$ is obtained as
\begin{equation*}
    \begin{aligned}
        b_{sr}(\mu) &= p_s \int_{\mathbb{R}} e^{\mu x} k_{sr}(x) \, \mathrm{d}x \\[1.5mm]
        & = p_s \left[ e^{AT} \right]_{sr} \frac{1}{\sqrt{4 \pi dT}} \int_{\mathbb{R}} e^{\mu x} e^{-\frac{x^2}{4dT}} \, \mathrm{d}x \\[1.5mm]
        & = p_s \left[ e^{AT} \right]_{sr} \frac{e^{d\mu^2 T}}{\sqrt{4 \pi dT}} \int_{\mathbb{R}} e^{-\frac{(x-2dT \mu)^2}{4dT}} \, \mathrm{d}x \\[1.5mm]
        & = p_s \, e^{d\mu^2 T} \left[ e^{AT} \right]_{sr}, & \quad s,r=1,2.
    \end{aligned}
\end{equation*}
Hence $B_\mu = P e^{\mu^2 DT} e^{AT} = P e^{(A + \mu^2 D)T} = P e^{M(i\mu)T}$.
Although $A$ and $D$ do not commute when $D \neq dI$, numerical evidence suggests that the identity holds also when $D\not = d I$, at least for $\mu > 0$ small enough. Thus, we used this identity to estimate the value of~\eqref{eq:approx_c_star}.
 
For the proof of Lemma~\ref{Lemma:fourier_decay}, we will use the following two lemmas.
\begin{lemma}[{\citet[Chapter $6$]{horn_topics_1991}}] \label{lemma_horn}
    Let $M \in \mathcal{M}_m(\mathbb{C})$ and let $(M + M^*)/2$ be its Hermitian part. Denote by $\lambda_{\max}\left((M + M^*)/2\right)$ the largest eigenvalue of $(M + M^*)/2$. Then
    \begin{equation} \label{eq:lemma_2}
        \|e^M\| \leq \exp\left(\lambda_{\max}\left(\frac{M+M^*}{2}\right)\right). 
    \end{equation}
\end{lemma}
\begin{lemma} \label{lemma:lambdamax}
    Let $m \geq 1$, let $G_0 \in \mathcal{M}_m(\mathbb{C})$ be a Hermitian matrix, and let $D = \operatorname{diag}(d_1, \ldots, d_m)$ with $d_i > 0$ for $i = 1, \ldots, m$.
    Set $D_M := \max_{i} d_i$ and $D_m := \min_{i} d_i > 0$.
    Then, for all $a, b \geq 0$, the matrix $G := G_0 + (a-b) D$ is Hermitian and
    \begin{equation*}
        \lambda_{\max}(G) \leq \lambda_{\max}(G_0) + a D_M - b D_m.
    \end{equation*}
\end{lemma}
\begin{proof}
    Recall that if $G$ is a Hermitian matrix then
    \begin{equation*}
        \lambda_{\max}(G) = \max_{v \in \mathbb{C}^m,\;|v|=1} \langle G v, v \rangle.
    \end{equation*}
    For every $v \in \mathbb{C}^m$, we have
    \begin{align*}
        \langle Gv, v \rangle 
           = \left\langle G_0v,  v \right\rangle + a \langle Dv, v \rangle - b \langle Dv, v \rangle 
        \leq \lambda_{\max}\left( G_0 \right) +a D_M \langle v, v \rangle - b D_m \langle v, v \rangle,
    \end{align*}
    from which the claim follows, since $\langle v, v \rangle = |v|^2=1$.
\end{proof}
\begin{proof}[Proof of Lemma~\ref{Lemma:fourier_decay}]
    For every $y \in \mathbb{R}$, let $s = \operatorname{sgn}(y)$, $t > 0$. Then
    \begin{equation} \label{eq:lemma_1}
        \mathcal{F}[h](y) = \int_{\mathbb{R}} e^{-i(x - its)y} e^{A - (x - its)^2 D} \,\mathrm{d}x,  \quad \forall t > 0.
    \end{equation}
    To prove~\eqref{eq:lemma_1}, define
    \begin{equation*}
        H_y(z) := e^{-izy} e^{A - z^2 D}, \qquad z \in \mathbb{C},
    \end{equation*}
    which  is clearly entire on $\mathbb{C}$. For $r > 0$, consider the rectangle $\Pi_r$ with vertices
    \begin{equation*}
        -r, \quad r, \quad r-ist, \quad -r-ist.
    \end{equation*}
    We assume $y>0$, therefore $s = 1$ (the case $y <0$ is analogous).
    Since $H_y$ is entire, by Cauchy's theorem
    \begin{equation*}
        \int_{\partial \Pi_r} H_y(z)  \,\mathrm{d}z = 0
        \qquad \text{(equality component by component)}.
    \end{equation*}
    We orient the boundary $\partial \Pi_r$ positively.
    We decompose the boundary
    \begin{equation*}
        \Gamma = \partial \Pi_r = \Gamma_1 \cup \Gamma_2 \cup \Gamma_3 \cup \Gamma_4,
    \end{equation*}
    where
    
    \begin{minipage}[c]{0.45\textwidth}
        $\displaystyle
        \begin{aligned}
            \Gamma_1(\tau) &:= r + \tau i, & &-t \leq \tau \leq 0,\\
            \Gamma_2(\tau) &:= \tau, & &r \geq \tau \geq -r,\\
            \Gamma_3(\tau) &:= -r + \tau i, & &0 \geq \tau \geq -t,\\
            \Gamma_4(\tau) &:= \tau - ti, & &-r \leq \tau \leq r.
        \end{aligned}$
    \end{minipage}%
    \hfill
    \begin{minipage}[c]{0.4\textwidth}
        \centering
        \begin{tikzpicture}[scale=0.9,
            contour/.style={blue, thick, postaction={decorate},
                decoration={markings, mark=at position 0.55 with {\arrow{Stealth[length=2.5mm]}}}}]
        
            \def\R{2}    
            \def\T{1.5}  
        
            \fill[blue!6] (-\R,-\T) rectangle (\R,0);
        
            \draw[-{Stealth}, gray] (-2.9,0) -- (2.9,0) node[right, black] {$\operatorname{Re} z$};
            \draw[-{Stealth}, gray] (0,-2.3) -- (0,0.9) node[above, black] {$\operatorname{Im} z$};
        
            \draw[contour] (\R,-\T) -- (\R,0)    node[midway, right] {$\Gamma_1$};
            \draw[contour] (\R,0)   -- (-\R,0)   node[pos=0.25, above] {$\Gamma_2$};
            \draw[contour] (-\R,0)  -- (-\R,-\T) node[midway, left]  {$\Gamma_3$};
            \draw[contour] (-\R,-\T) -- (\R,-\T) node[pos=0.75, below] {$\Gamma_4$};
        
        
            \fill (\R,0)    circle (1.5pt) node[above right] {$r$};
            \fill (-\R,0)   circle (1.5pt) node[above left]  {$-r$};
            \fill (\R,-\T)  circle (1.5pt) node[below right] {$r-it$};
            \fill (-\R,-\T) circle (1.5pt) node[below left]  {$-r-it$};
        
            \draw[gray] (-0.08,-\T) -- (0.08,-\T);
            \node[right, font=\small] at (0.08,-\T+0.18) {$-it$};
        
        \end{tikzpicture}
    \end{minipage}

   Therefore, we obtain
    \begin{equation} \label{eq:Cauchy_theorem}
        \begin{aligned} 
            0 &= \int_{\Gamma} H_y(z)  \,\mathrm{d}z 
            = \sum_{j=1}^{4} \int_{\Gamma_j} H_y(z)  \,\mathrm{d}z \\
            &= i\int_{-t}^{0} H_y(r + \tau i)  \,\mathrm{d}\tau 
            - \int_{-r}^{r} H_y(\tau)  \,\mathrm{d}\tau 
            - i\int_{-t}^{0} H_y(-r + \tau i)  \,\mathrm{d}\tau 
            + \int_{-r}^{r} H_y(\tau - ti)  \,\mathrm{d}\tau \\
            &=: \text{I}_r + \text{II}_r + \text{III}_r + \text{IV}_r.
        \end{aligned}
    \end{equation}
    It is easy to see that both $\text{I}_r$ and $\text{III}_r $ tend to 0 as $r \to + \infty$.
    Indeed on $\Gamma_1$ 
    \begin{equation*}
        \|H_y(r+i\tau) \| = e^{\tau y} \|e^{A - (r+i \tau)^2 D} \| \leq e^{\tau y} e^{\lambda_{\max}\left(\frac{A+A^*}{2}-(r^2-\tau^2)D\right)} ,\qquad -t \leq \tau \leq 0,
    \end{equation*}
    using Lemma~\ref{lemma_horn}.

    We can now use Lemma~\ref{lemma:lambdamax} with $G_0 = (A+A^*)/2$, $a=0$, $b=r^2 - \tau^2 > 0$, having assumed $r > t$.
    Recalling that $-t \leq \tau \leq 0$ and $y > 0$, we obtain
    \begin{equation*} 
        \|H_y(r+i\tau)\|\leq  e^{\tau y}  e^{\lambda_{\max}\left(\frac{A+A^*}{2}\right)}e^{-(r^2-\tau^2) D_m} \leq e^{\lambda_{\max}\left(\frac{A+A^*}{2}\right)} e^{t^2 D_m} e^{-r^2 D_m}, 
    \end{equation*}
    so that $\|\text{I}_r\| \leq t \exp{\left( \lambda_{\max}\left((A+A^*)/2\right) \right)} e^{t^2 D_m} e^{-r^2 D_m} \to 0$ as $r \to + \infty.$
    Similarly for $\text{III}_r$. 

    From~\eqref{eq:Cauchy_theorem} and letting $r \to + \infty$, we then obtain
    \begin{equation*} 
        \lim_{r \to +\infty} \text{IV}_r = - \lim_{r \to +\infty} \text{II}_r = \mathcal{F}[h](y),
    \end{equation*}
    i.e.~\eqref{eq:lemma_1}.
    
    We now wish to estimate~\eqref{eq:lemma_1}. Observe that, using Lemmas~\ref{lemma_horn} and~\ref{lemma:lambdamax}, we obtain
    \begin{equation} \label{eq:lemma_11} 
        \left\|\exp\left(A - (x - its)^2 D\right)\right\| 
        \leq \exp\left(\lambda_{\max}\left(\frac{A+A^*}{2}\right) 
        - D_m  x^2 + D_M  t^2\right). 
    \end{equation}
    Now, for all $t > 0$,
    \begin{multline}
    \label{ineq_fhat}
        \|\mathcal{F}[h](y)\| 
         \leq \int_{\mathbb{R}} \left |\exp\left(-i(x-its)y\right)\right | 
        \left\|\exp\left(A-(x-its)^2 D\right)\right\| \,\mathrm{d}x \\
        \leq \exp\left(\lambda_{\max}\left(\frac{A+A^*}{2}\right)\right) 
        \exp\left(-t|y| + D_M  t^2\right) 
        \int_{\mathbb{R}} \exp\left(-D_m  x^2\right) \,\mathrm{d}x.
    \end{multline}
    Since~\eqref{ineq_fhat} is true for all $t > 0$, we can choose $t^* = |y|/(2D_M)$, so that 
    \begin{equation*}
        - t^*|y| + D_M  (t^*)^2 = -\dfrac{|y|^2}{4D_M}.
    \end{equation*}
    Substituting $t^*$ into~\eqref{ineq_fhat} then yields
    \begin{equation*}
        \|\mathcal{F}[h](y)\| \leq  e^{\lambda_{\max}\left(\frac{A+A^*}{2}\right)}\int_{\mathbb{R}} e^{-D_m  x^2} \,\mathrm{d}x \cdot \exp\left(-\frac{y^2}{4D_M}\right).
    \end{equation*}
    Setting $C = \exp\left(\lambda_{\max}\left( (A+A^*)/2\right)\right) \cdot \int_{\mathbb{R}} \exp{(-D_m x^2)} \,\mathrm{d}x < +\infty$ and $\kappa =1/(4D_M)$, we obtain
    \begin{equation*}
        \|\mathcal{F}[h](y)\| \leq C \cdot e^{-\kappa y^2}, \quad y \in \mathbb{R}.
    \end{equation*}
    The estimate for $g= \exp ( {(A - x^2 D)T} )$ follows by applying the above with $A$ and $D$ replaced by $AT$ and $DT$.
\end{proof}
    
\end{appendix}

\bibliographystyle{plainnat}
\bibliography{biblio}

\end{document}


\begin{center}
    {\large\textbf{Supplementary Material}}

    \bigskip
    \textbf{Spreading speed of an impulsive reaction--diffusion system modelling vector-borne epidemics in a seasonal environment}

    \medskip
    Michela Sabbatino$^{*}$, Andrea Pugliese$^{*}$ and Cinzia Soresina$^{*}$

    \medskip
    {\small $^{*}$Department of Mathematics, University of Trento, Italy}
\end{center}

\section*{Scenario B} \label{section: Scenario B}
In this section, we consider initial conditions concentrated around the midpoint of the spatial domain, which model a localised epidemic outbreak.
This scenario differs qualitatively from the scenario proposed in the article in Section~3 of the main article: instead of a single front moving from left to right, the infection propagates in both directions simultaneously, generating two symmetric travelling fronts expanding outward from the initial outbreak region.

More precisely, the initial conditions are Gaussian functions centred at the midpoint of the spatial domain, representing a localised epidemic outbreak
\begin{equation*}
   \begin{cases}
        I_0(x) = \bar I_0 \exp\left( -\dfrac{(x - L/2)^2}{2\sigma^2} \right), \\[6mm]
        Y_0(x) = \bar Y_0 \exp\left( -\dfrac{(x - L/2)^2}{2\sigma^2} \right),
   \end{cases}
   \quad x \in [0, L],
\end{equation*}
where $L=1700$ is the total domain length, the parameter $\sigma = 8$ km regulates the spatial width of the initial outbreak region and all the other parameters are as in Table~1 of the main article.

\begin{figure}
    \centering        
    \includegraphics[width=0.8\textwidth]{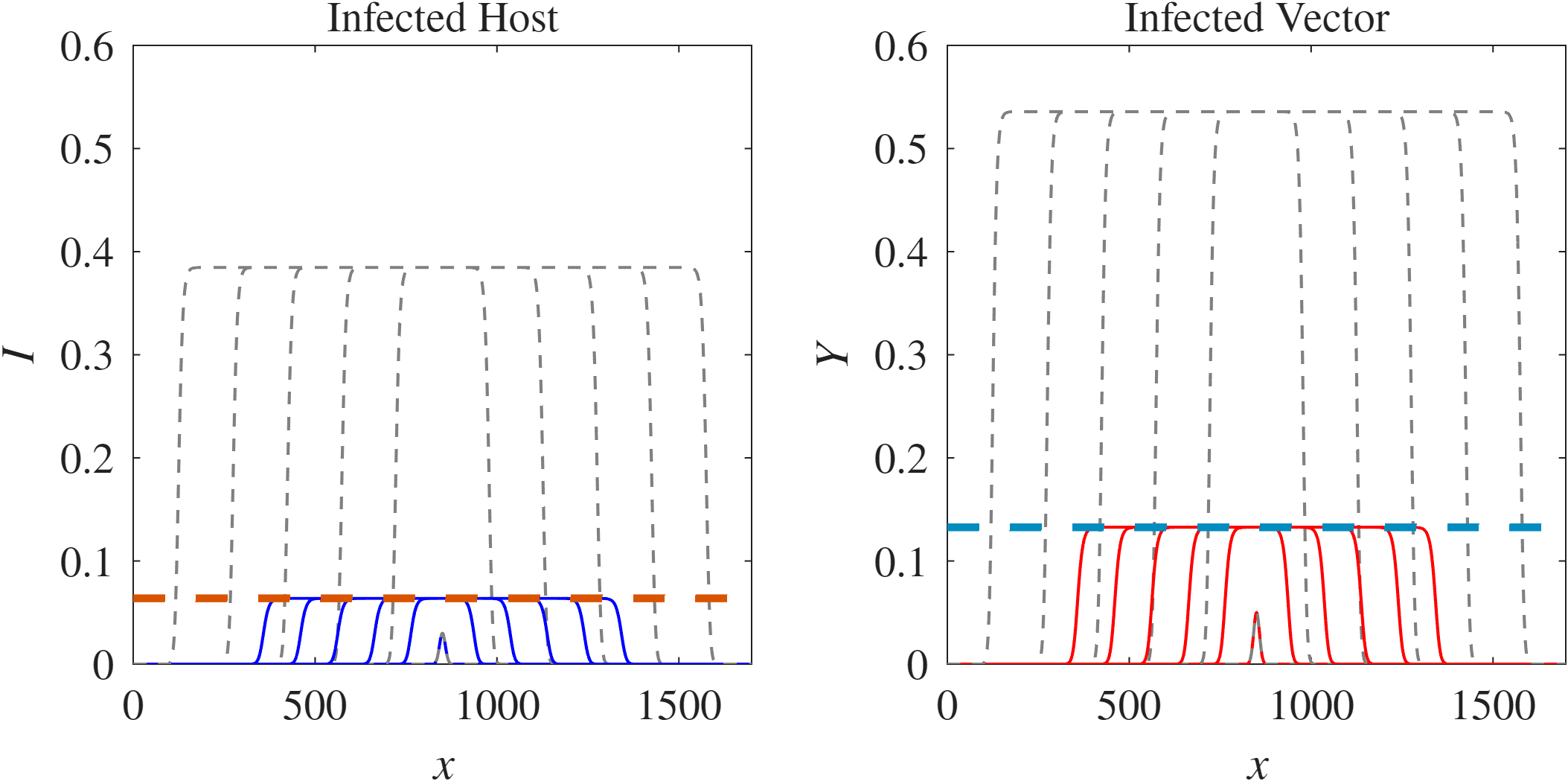}
    \caption{Spatial profiles of the infected hosts $I$ (left panel, blue curves) and the infected vectors $Y$ (right panel, red curves) at the beginning of each season $t = 0$, for Gaussian initial conditions centred at $x = L/2$.
    The coloured dashed lines indicate the seasonal fixed point $E_F$, while the grey dashed lines represent the corresponding profiles of the autonomous model without seasonality.}
    \label{fig:Seasonal_Spatial_Evolution_T_fig_B}
\end{figure}

Figure~\ref{fig:Seasonal_Spatial_Evolution_T_fig_B} shows the spatial profiles of infected hosts $I$ (blue curves) and infected vectors $Y$ (red curves) at the beginning of each season (at time $t=0$).
The profiles clearly show two fronts propagating symmetrically to the left and to the right of the initial outbreak region centred at $x = L/2$.
Behind each front, the profiles at the beginning of each season converge to the seasonal fixed point $E_F$, while ahead of the fronts the system remains close to the disease-free state $E_0$, consistently with point~a) of Theorem~2 of the main article.

For comparison, the grey dashed lines show the corresponding profiles of the autonomous model, obtained with the same parameters but without seasonality.

\begin{figure}
    \centering
    \begin{minipage}{0.48\textwidth}
        \centering
        \includegraphics[width=\linewidth]{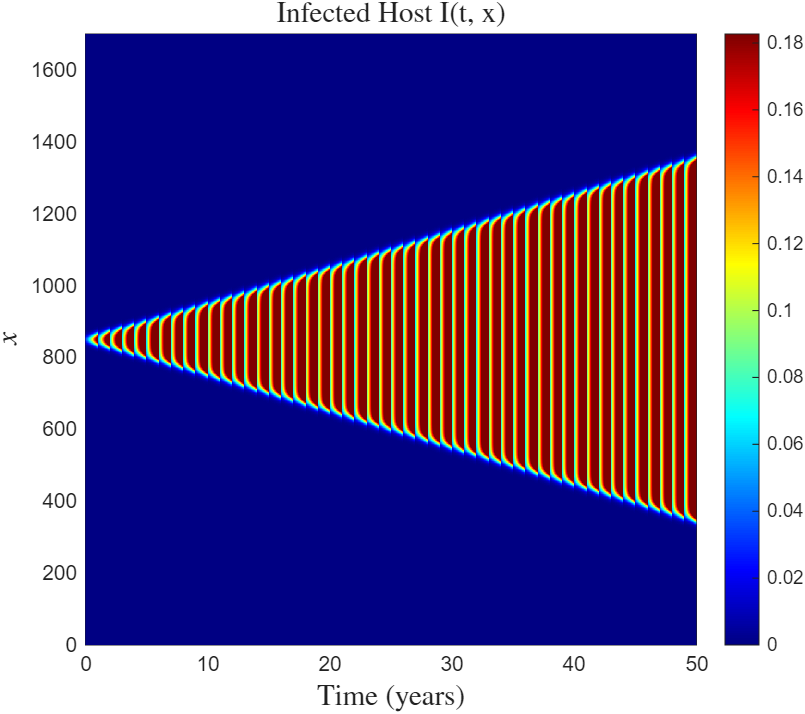}
    \end{minipage}
    \hfill
    \begin{minipage}{0.48\textwidth}
        \centering
        \includegraphics[width=\linewidth]{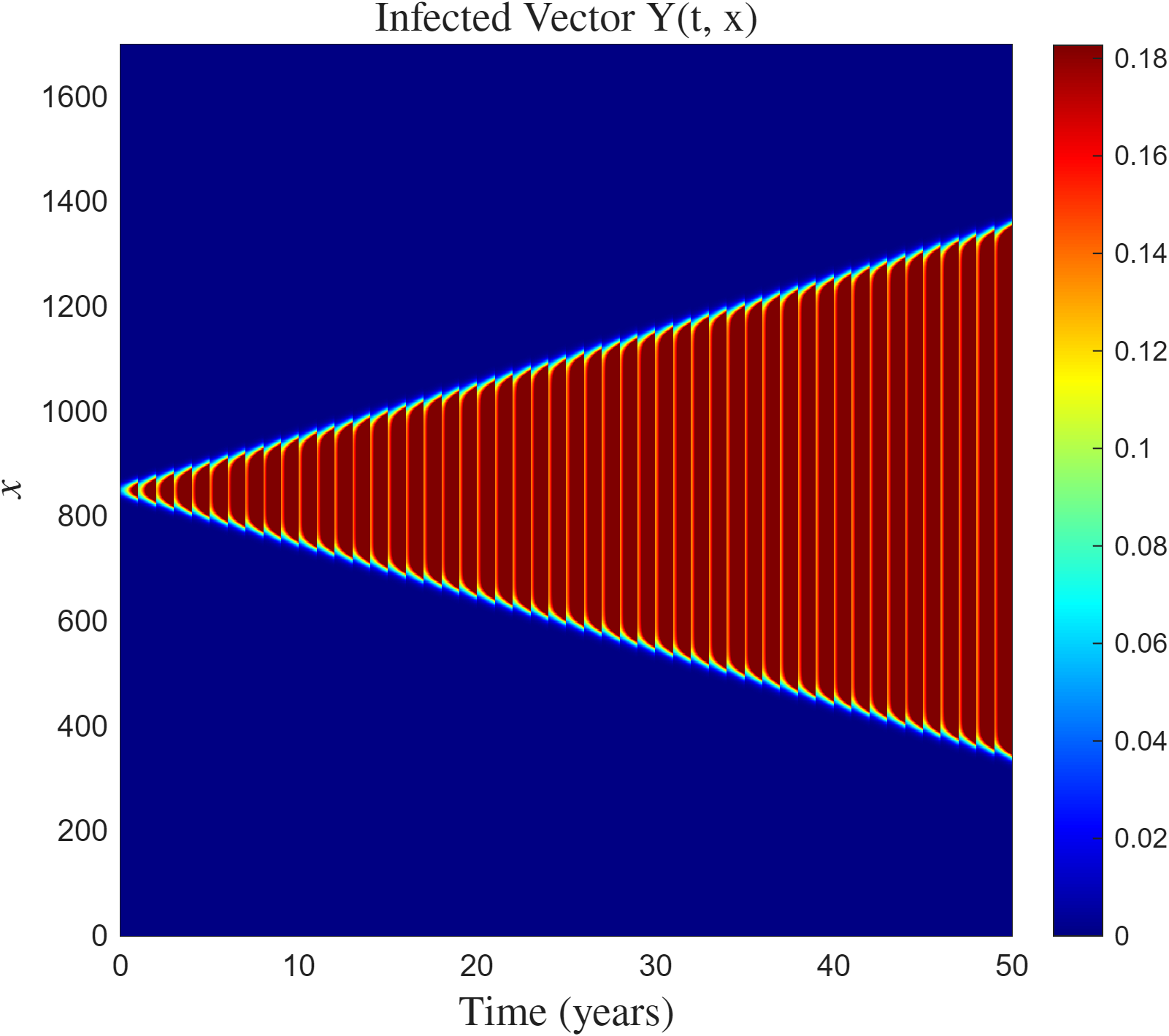}
    \end{minipage}
    \caption{Spatio-temporal evolution of infected hosts $I(t,x)$ (left) and infected vectors $Y(t,x)$ (right) over $50$ years, for Gaussian initial conditions centred at $x = L/2$.
    Each year corresponds to an active season of length $T = 4$ months.
    The two boundaries of the infected region advance linearly in time, consistently with the existence of an asymptotic spreading speed $c^*$.}
    \label{fig:Seasonal_Time_Spatial_Evolution_Host_Vector_B}
\end{figure}

The long-term spatio-temporal evolution is shown in Figure~\ref{fig:Seasonal_Time_Spatial_Evolution_Host_Vector_B}, which displays the behaviour of infected hosts $I(t, x)$ (left panel) and infected vectors $Y(t, x)$ (right panel) over $50$ years as a function of time and space.
Since the initial infection is centred at $x = L/2$, it splits into two fronts that move symmetrically towards the boundaries of the domain, forming a V-shaped pattern in the $(t,x)$-plane.
The dynamics of $I$ and $Y$ are very similar, reflecting the strong coupling between the host and vector populations.

\begin{figure}
    \centering
    \includegraphics[width=0.35\linewidth]{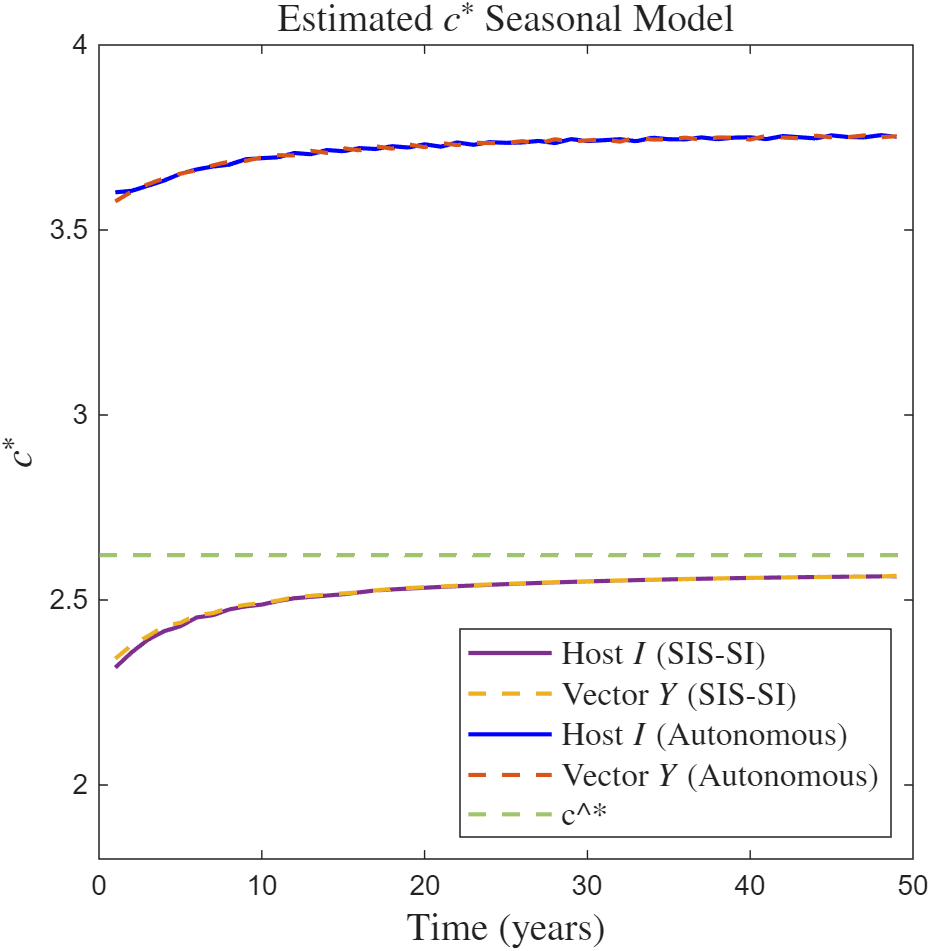}
    \caption{Propagation speed $c_{\text{num}}(n)$ defined in~(27), for infected hosts $I$ (solid purple line) and infected vectors $Y$ (dashed yellow line) in system~(18), expressed per unit of time of the active season.
    The green dashed line marks the theoretical value $c^* \approx 2.6213$~km\,month$^{-1}$ ($10.49$~km per season) given by~(26).
    For comparison, the solid blue and dashed red lines show the corresponding speeds for the autonomous model without seasonality.}
    \label{fig:Speed_Season_B}
\end{figure}

Finally, Figure~\ref{fig:Speed_Season_B} shows the numerically estimated propagation speed $c_{\mathrm{num}}(n)$ defined in~(27) of the main article and measured on the right-hand front, for infected hosts and infected vectors, together with the theoretical value $c^*$.
After an initial transient, in which the speed is larger than $c^*$ and decreases towards it, both curves approach $c^* \approx 2.62$~km\,month$^{-1}$ (i.e.\ $10.49$~km per season), the same value obtained in the scenario of the main article.
This confirms that the asymptotic propagation speed $c^*$ is independent of the choice of initial condition, in agreement with point~a) of Theorem~2 of the main article.

\newpage
\subsubsection*{SIR-SI model} \label{section: Scenario B (SIR)}

\begin{figure}
    \centering        
    \includegraphics[width=0.8\textwidth]{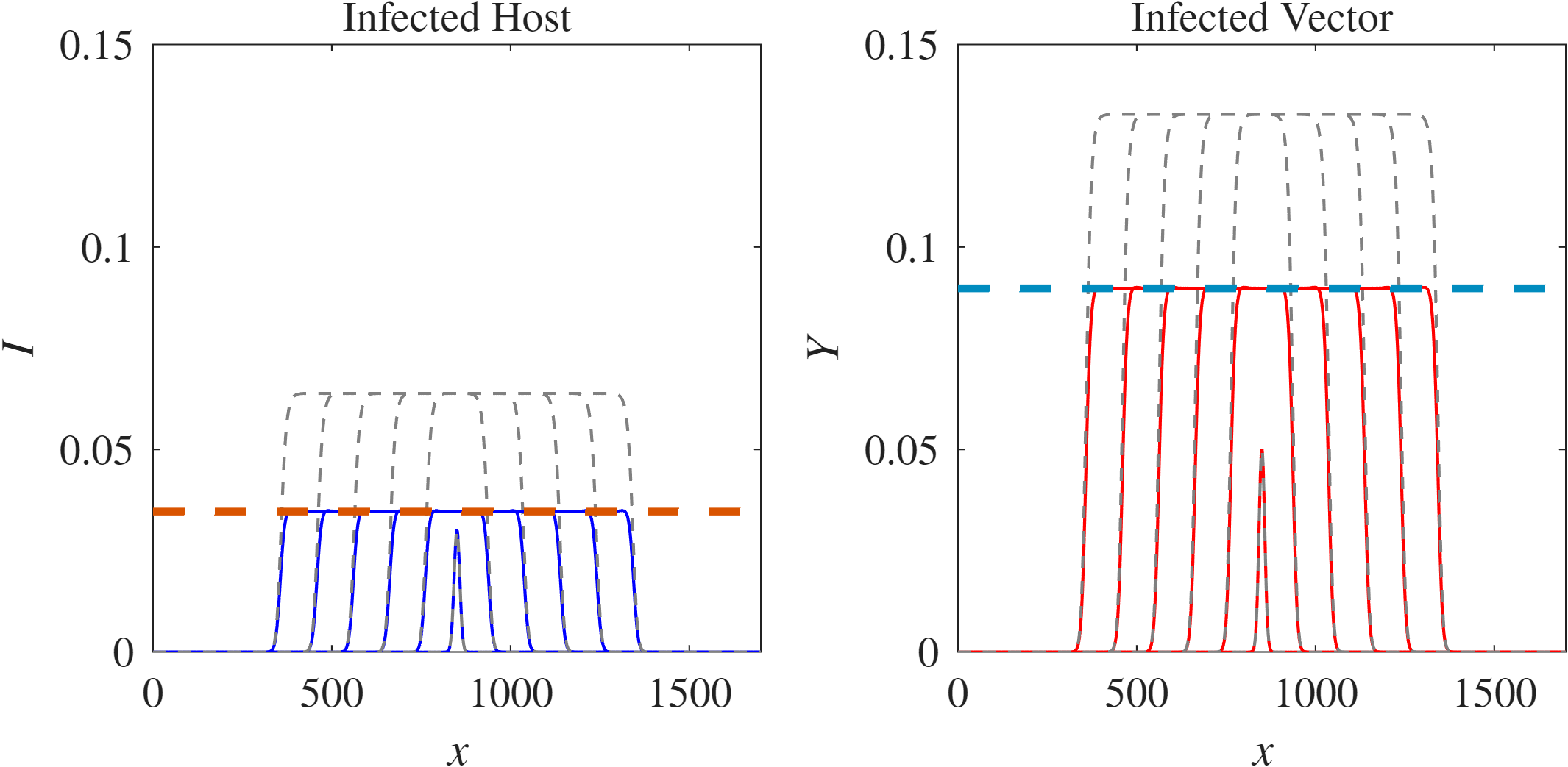}
    \caption{Spatial profiles of the infected hosts $I$ (left panel, blue curves) and the infected vectors $Y$ (right panel, red curves) at the beginning of each season $t = 0$for the SIR--SI model, with Gaussian initial conditions centred at $x = L/2$.
    The coloured dashed lines indicate the seasonal fixed point $E_F^{\mathrm{SIR}}$, while the grey dashed lines show the corresponding profiles of the SIS--SI model.}
    \label{fig:Seasonal_Spatial_Evolution_T_fig_B_SIR}
\end{figure}

We now consider the SIR--SI model, system~(28) of the main article, with the same Gaussian initial conditions.
Figure~\ref{fig:Seasonal_Spatial_Evolution_T_fig_B_SIR} illustrates the spatial profiles of the infected hosts $I$ (blue curves) and the infected vectors $Y$ (red curves) at the beginning of each season (at time $t=0$), for the SIR-SI system~(26).
By comparison, the grey dashed curves represent the corresponding spatial profiles of the SIS–SI model.
Both models exhibit two fronts propagating symmetrically to the left and right from the initial outbreak region centred at $x=L/2$.
Furthermore, in this scenario, the SIR–SI model reaches a lower peak infection level than the SIS- SI model, resulting in profiles with a reduced maximum value of the fixed point.

\begin{figure}
    \centering
    \begin{minipage}{0.48\textwidth}
        \centering
        \includegraphics[width=\linewidth]{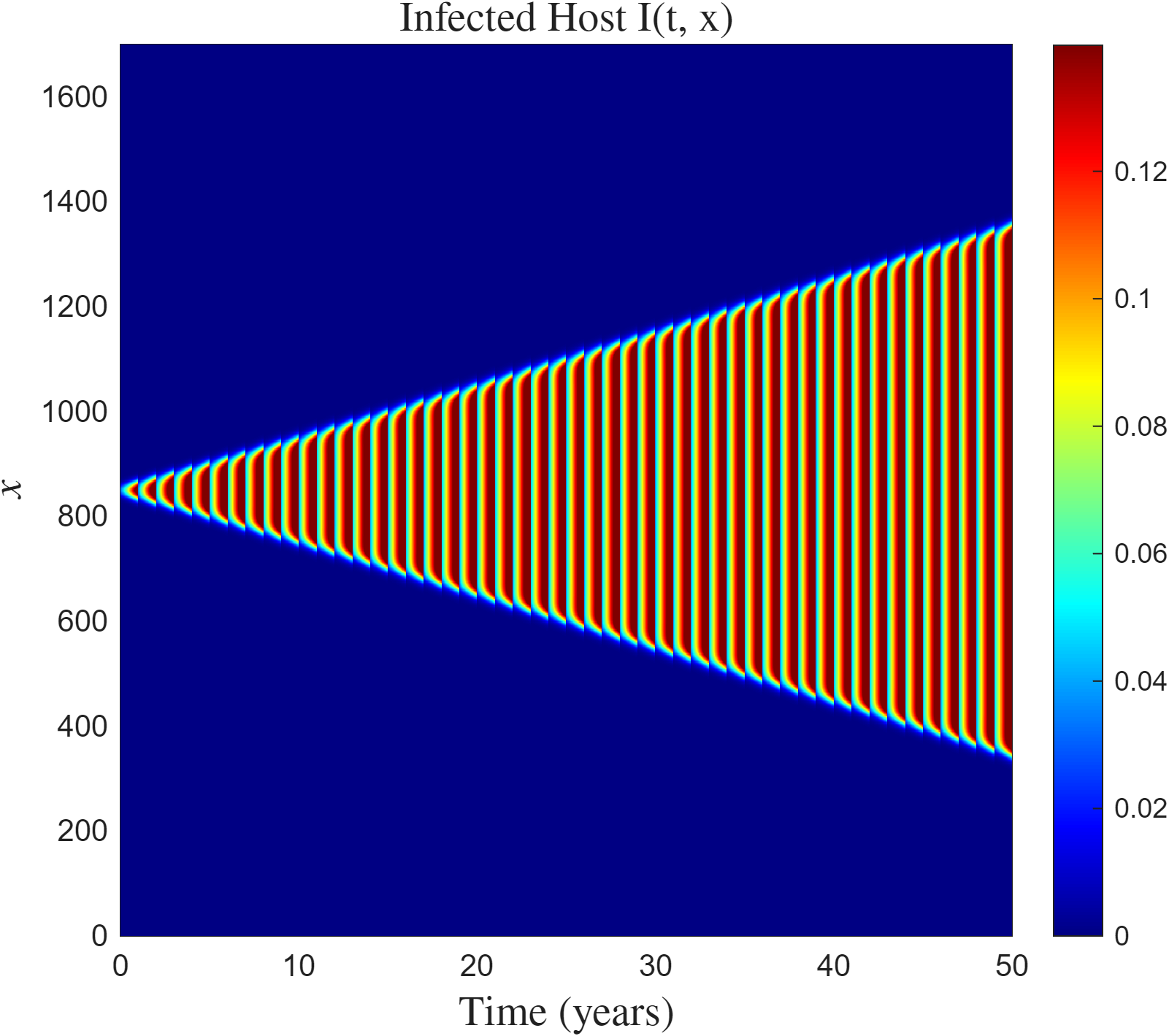}
    \end{minipage}
    \hfill
    \begin{minipage}{0.48\textwidth}
        \centering
        \includegraphics[width=\linewidth]{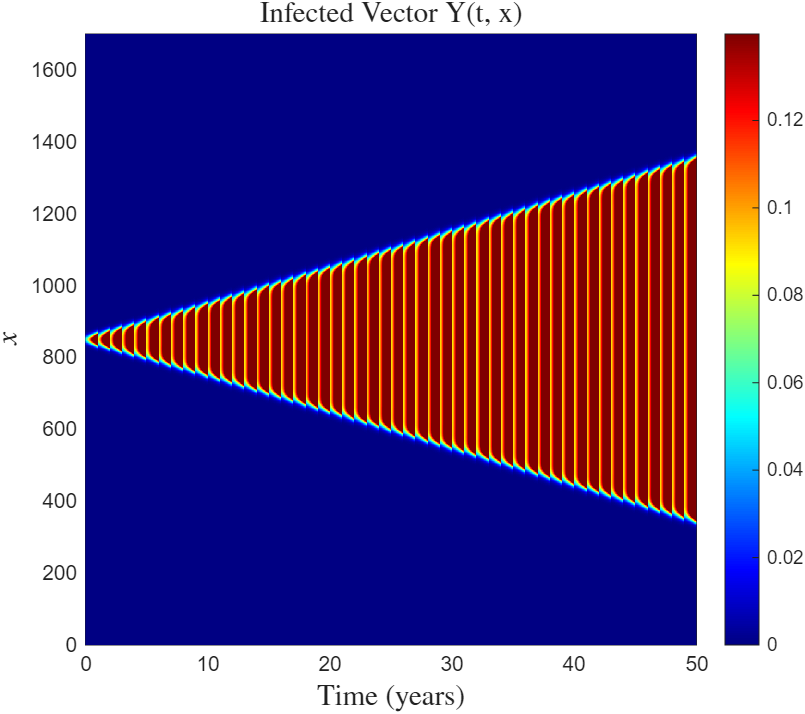}
    \end{minipage}
    \caption{Spatio-temporal evolution of infected hosts $I(t,x)$ (left) and infected vectors $Y(t,x)$ (right) over $50$ years for the SIR--SI model, with Gaussian initial conditions centred at $x = L/2$.
    The two boundaries of the infected region advance at an approximately constant speed.}
    \label{fig:Seasonal_Time_Spatial_Evolution_Host_Vector_B_SIR}
\end{figure}

The corresponding spatio-temporal evolution is shown in Figure~\ref{fig:Seasonal_Time_Spatial_Evolution_Host_Vector_B_SIR}, which displays the behaviour of infected hosts $I(t, x)$ (left panel) and infected vectors $Y(t, x)$ (right panel) over $50$ years as a function of year $n$ and space $x$.
As for the SIS--SI model, the infection splits into two symmetric fronts, which form a V-shaped pattern in the $(t,x)$-plane and advance at an approximately constant speed, consistently with the behaviour observed in the main article.

